\documentclass[10pt, final, twocolumn, twoside, romanappendices]{IEEEtran}

\usepackage{amsmath,amssymb,amsthm}
\usepackage{graphicx}
\usepackage{cite}
\usepackage[caption=false,font=footnotesize]{subfig}
\usepackage{acronym}
\usepackage{array}
\usepackage{booktabs}
\usepackage{enumitem}
\setlist[enumerate]{leftmargin=13pt,labelsep=0.5em}
\usepackage{xcolor}
\usepackage{float}
\usepackage{cite}
\usepackage{psfrag}
\usepackage{makecell}
\usepackage{algorithm}
\usepackage{algpseudocode}
\usepackage{acronym}
\usepackage{mathrsfs}
\usepackage{array}
\usepackage{booktabs}
\usepackage{enumitem}
\setlist[enumerate]{leftmargin=13pt,labelsep=0.5em}
\usepackage{changepage}

\DeclareMathOperator*{\argmax}{arg\,max}

\def\cA{{\mathcal{A}}} \def\cB{{\mathcal{B}}} \def\cC{{\mathcal{C}}} \def\cD{{\mathcal{D}}}
\def\cE{{\mathcal{E}}} \def\cF{{\mathcal{F}}}  
 \def\cK{{\mathcal{K}}} \def\cL{{\mathcal{L}}} \def\cM{{\mathcal{M}}} 
\def\cP{{\mathcal{P}}} \def\cR{{\mathcal{R}}} \def\cS{{\mathcal{S}}} \def\cT{{\mathcal{T}}}
\def\cU{{\mathcal{U}}}  \def\cX{{\mathcal{X}}}
\def\cV{{\mathcal{V}}} \def\cQ{{\mathcal{Q}}}
\def\cO{{\mathcal{O}}}

\def\ba{{\mathbf{a}}}  \def\bff{{\mathbf{f}}} \def\bg{{\mathbf{g}}}
 \newcommand{\bm}{{\mathbf{m}}} \newcommand{\bn}{{\mathbf{n}}}  \newcommand{\bu}{{\mathbf{u}}}
\newcommand{\bs}{{\mathbf{s}}} \newcommand{\bv}{{\mathbf{v}}} \newcommand{\bw}{{\mathbf{w}}} \newcommand{\bx}{{\mathbf{x}}} \newcommand{\by}{{\mathbf{y}}}
\def\bA{{\mathbf{A}}} \def\bF{{\mathbf{F}}} \def\bG{{\mathbf{G}}} \def\bH{{\mathbf{H}}} \def\bR{{\mathbf{R}}}
\def\bI{{\mathbf{I}}} \def\bP{{\mathbf{P}}}  \def\bW{{\mathbf{W}}} \def\bM{{\mathbf{M}}}
\def\bX{{\mathbf{X}}} 
\def\bSigma{{\mathbf{\Sigma}}} \def\bTheta{{\mathbf{\Theta}}} \def\be{{\mathbf{e}}}
\def\bLambda{{\mathbf{\Lambda}}}
\def\bz{{\mathbf{z}}} 

\newcommand{\C}{\mathbb{C}}
\newcommand{\R}{\mathbb{R}}
\DeclareMathOperator{\diag}{diag}
\DeclareMathOperator{\relu}{ReLU}
\DeclareMathOperator{\layernorm}{LayerNorm}
\newcommand{\mlp}[1]{\mathrm{MLP}_{#1}}
\newcommand{\herm}{^{\mathrm{H}}}
\newcommand{\tran}{^{\mathrm{T}}}
\newcommand{\figref}[1]{Figure~\ref{#1}}
\newcommand{\tabref}[1]{Table~\ref{#1}}
\newcommand{\secref}[1]{Section~\ref{#1}}
\newcommand{\kimname}{Deferred acceptance}
\newcommand{\Ntx}{N_{\mathrm{TX}}} \newcommand{\Nrx}{N_{\mathrm{RX}}}
\newcommand{\NtxRF}{N_{\mathrm{TX}}^{\mathrm{RF}}} \newcommand{\NrxRF}{N_{\mathrm{RX}}^{\mathrm{RF}}}

\acrodef{BS}{base station}
\acrodefplural{BS}{base stations}
\acrodef{UE}{user equipment}
\acrodefplural{UE}{user equipments}
\acrodef{BF}{beamforming}
\acrodef{CSI}{channel state information}
\acrodef{LOS}{line-of-sight}
\acrodef{CPU}{central processing unit}
\acrodef{mmWave}{millimeter wave}
\acrodef{GNN}{graph neural network}
\acrodef{CF-mMIMO}{cell-free massive MIMO}
\acrodef{DFT}{discrete Fourier transform}
\acrodef{FFT}{fast Fourier transform}
\acrodef{RF}{radio frequency}
\acrodef{TDD}{time-division duplex}
\acrodef{SINR}{signal-to-interference-plus-noise ratio}
\acrodef{MMSE}{minimum mean square error}
\acrodef{WMMSE}{weighted minimum mean square error}
\acrodef{FP}{fractional programming}
\acrodef{LMMSE}{linear minimum mean square error}
\acrodef{SLNR}{signal-to-leakage-and-noise ratio}
\acrodef{HBF}{hybrid beamforming}
\acrodef{DBF}{digital beamforming}
\acrodef{UPA}{uniform planar array}
\acrodef{SGD}{stochastic gradient descent}
\acrodef{ReLU}{Rectified Linear Unit}
\acrodef{MLP}{multi-layer perceptron}
\acrodef{LS}{least squares}
\acrodef{BCD}{block coordinate descent}
\acrodef{OFDM}{orthogonal frequency-division multiplexing}
\acrodef{NMSE}{normalized mean square error}
\acrodef{DM-RS}{demodulation reference signal}
\acrodef{MAPPO}{multi-agent proximal policy optimization}
\acrodef{BSUA}{beam selection and \ac{UE} association}
\acrodef{CI}{confidence interval}

\begin{document}

\title{Distributed Graph Neural Network for Scalable Beam Configuration in Cell-Free MIMO Networks}

\author{
    Seunghun~Lee,~\IEEEmembership{Graduate Student Member,~IEEE},
    Jaebum~Park,~\IEEEmembership{Graduate Student Member,~IEEE},\\    Hyuncheol~Park,~\IEEEmembership{Life~Senior~Member,~IEEE},
    and Robert~W.~Heath,~Jr.,~\IEEEmembership{Fellow,~IEEE}
\thanks{S. Lee and H. Park are with the School of Electrical Engineering, Korea Advanced Institute of Science and Technology, Daejeon 34141, Republic of Korea (e-mail: \{seunghun21, hcpark\}@kaist.ac.kr).}
\thanks{J. Park and R. W. Heath, Jr. (corresponding author) are with the Department of Electrical and Computer Engineering, University of California at San Diego, La Jolla, CA 92093, USA (e-mail: \{jp261, rwheathjr\}@ucsd.edu).}
\thanks{This work was supported in part by the National Science Foundation under Grant No. ECCS-2414678, in part by the IITP-ITRC grant funded by the Korean government (MSIT) (IITP-2026-RS-2023-00259991), and in part by the Institute of Information \& Communications Technology Planning \& Evaluation (IITP) under the 6G$\cdot$Cloud Research and Education Open Hub (IITP-2026-RS-2024-00428780) grant funded by the Korean government (MSIT).}}

\maketitle

\begin{abstract}
Cell-free MIMO networks with hybrid beamforming must decide jointly which base stations (BSs) serve each user equipment (UE) and which analog beams carry each stream.
A central processor can make this decision with the channels of all BSs. Collecting these channels, however, takes a growing share of each coherence block as the network grows.
Decisions taken at each BS alone avoid this cost but ignore the interference caused to the UEs of other BSs.
In this paper, we propose a distributed beam configuration method in which each BS runs a graph neural network (GNN) on its own channels and nominates beam pairs to the central processor.
The central processor resolves the conflicts between the BSs.
The BSs then refine the selected pairs by a local swap search with the interference information returned by the central processor.
We evaluate all methods by an effective sum rate that charges the pilots, the exchanged bits, and the latency of each exchange against the coherence block.
Simulation results show that the proposed method attains up to 1.32 times the effective sum rate of greedy selection with compressed uploads and about 1.5 times that of a local association design.
A single trained model serves networks of different sizes and with different BS hardware without retraining.
\end{abstract}


\section{Introduction}\label{sec:intro}
\IEEEPARstart{C}{ell}-free massive multiple-input multiple-output (MIMO), or CF-mMIMO, serves each \ac{UE} from multiple \acp{BS} without cell boundaries, which reduces the cell-edge rate loss of cellular networks and provides more uniform rates across the coverage area~\cite{Ngo:2017}.
The high propagation loss of the \ac{mmWave} bands makes narrow analog beams from large arrays essential, and \ac{HBF}, in which each \ac{BS} serves at most as many data streams as it has \ac{RF} chains, has become the standard transceiver structure for such arrays~\cite{ElAyach:2014,Heath:2016}. CF-mMIMO with \ac{HBF} in \ac{mmWave} bands thus requires a joint design of the \ac{BS}--\ac{UE} association, the data stream allocation to \acp{UE}, and the beam configuration.

\begin{figure}[t]
    \centering
    \includegraphics[width=0.8\columnwidth]{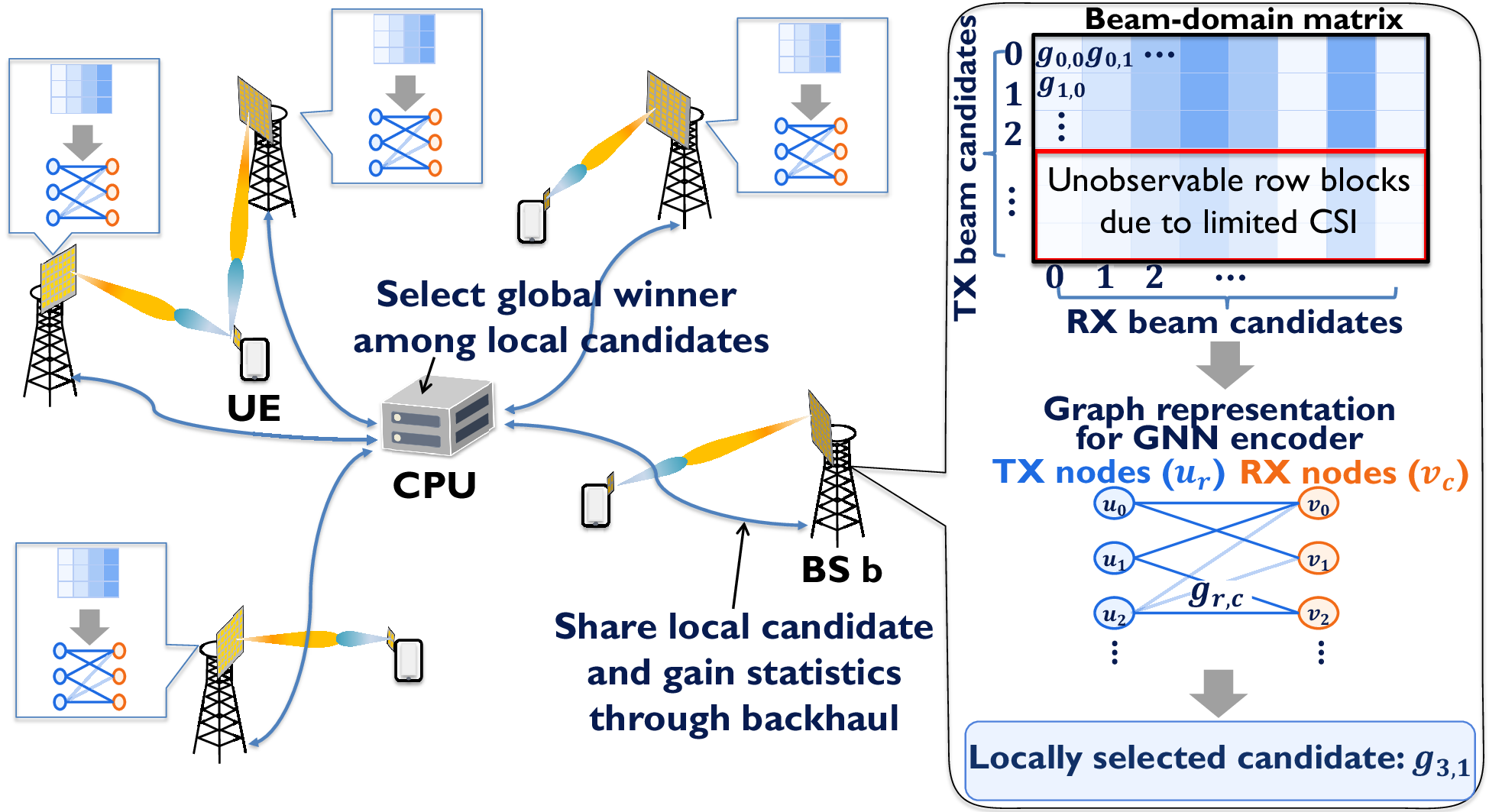}
    \caption{ 
    One step of the proposed distributed \ac{GNN}-based beam configuration. \ac{BS} $b$ computes from its local \ac{CSI} only its row block of the beam-domain gain matrix, shown at the right with the bipartite graph of the \ac{GNN} encoder. Each \ac{BS} uploads the column statistics of its row block, then selects local candidate beam pairs and sends the \ac{CPU} the index, the score, and a sparse gain row of each pair. The \ac{CPU} returns the column statistics of the gain matrix, the accepted pair indices, and the resulting interference, so no \ac{BS} uploads its row block of the gain matrix.
    }
    \label{fig:schematic_illustration}
\end{figure}

This joint design can be split across the \acp{BS}, with each \ac{BS} selecting its \acp{UE} and beams from its own \ac{CSI}. Such a distributed design avoids the \ac{CSI} upload of a central design, which occupies a larger part of each coherence block as the number of \acp{UE} grows~\cite{Bjornson:2020s}. Without an exchange, however, each \ac{BS} cannot control the interference that it causes to the \acp{UE} of other \acp{BS}. We propose a distributed design in which each \ac{BS} selects and refines its beams from its own \ac{CSI} and exchanges gain statistics and sparse gain rows through the \ac{CPU}. \figref{fig:schematic_illustration} gives an overview of the proposed method, which Sections~\ref{sec:method} and~\ref{sec:distributed} detail.

\subsection{Prior work on cell-free MIMO networks}
Prior studies on cooperative and cell-free MIMO networks differ in what the \acp{BS} share. In centralized processing, as in cloud radio access networks, the \acp{BS} forward both the data and the \ac{CSI} to a central processor that designs the beams of all \acp{BS}~\cite{Mobini:2025}, also with hybrid precoding for cooperative multiuser massive MIMO~\cite{Lee:2017} and over fronthaul links that carry quantized baseband signals~\cite{Femenias:2019}. In coordinated beamforming, which is the setting of this paper, each \ac{BS} holds only the data of its own streams and coordinates its beams with the other \acp{BS} through \ac{CSI} or a few exchanged parameters~\cite{Yin:2025}. 

Within coordinated beamforming, centralized designs collect the \ac{CSI} of all \acp{BS} at a central processor and optimize the beams jointly, as in \ac{WMMSE} optimization for the MIMO interfering broadcast channel~\cite{Shi:2011}, joint user association and \ac{HBF} for ultra-dense \ac{mmWave} networks in our earlier work~\cite{Park:2019} and for cell-free \ac{mmWave} MIMO~\cite{Liu:2022}, supervised beam selection trained on optimized labels~\cite{Yetis:2021}, matching-based beam selection~\cite{Kim:2023m}, and \ac{FP}-based joint scheduling and \ac{BF} for cell-free networks~\cite{Ammar:2022}. The backhaul transmission time for \ac{CSI} aggregation, however, grows with the number of \acp{UE}~\cite{Bjornson:2020s} and bounds the gain of cooperation once it is charged against the coherence block~\cite{Lozano:2013}.

In user-centric cell-free networks, access point selection decides which \acp{BS} serve each \ac{UE} but not which beams they use. Prior work selected the access points by large-scale-fading rules~\cite{Bjornson:2020s}, by optimization~\cite{Ammar:2022}, and by \acp{GNN} trained to predict the serving links from a few received-power measurements~\cite{Ranasinghe:2021}. These designs fix the association before the interference of the chosen beams is known.

Distributed designs configure the beams at each \ac{BS} from local \ac{CSI} without any inter-\ac{BS} exchange, as in the local beam selection with \ac{BS}--\ac{UE} association~\cite{Xin:2026} and team-\ac{MMSE}-based precoding~\cite{Miretti:2022}. Without an exchange that reflects the instantaneous inter-\ac{BS} channels, each \ac{BS} accounts for the interference it causes only through channel statistics, so that the sum rate falls short of the centralized design~\cite{Bjornson:2020}.

Learning-based distributed designs remove the run-time exchange or replace it with predicted or delayed information. Distributed reinforcement learning in cellular networks lets each \ac{BS} use the interference information that neighboring \acp{BS} exchanged in the previous slot~\cite{Ge:2024}, multi-agent reinforcement learning selects the analog beams of each \ac{BS} without any exchange at run time~\cite{Li:2024}, and broad learning with features split across the \acp{BS} aligns the \ac{DFT} beams of a \ac{mmWave} cell-free downlink~\cite{Zhang:2023}. Our prior work~\cite{Lee:2025} trains a multi-agent policy for fixed \ac{UE} positions and approximates the inter-\ac{BS} interference by the \ac{LOS} paths predicted from the positions, which ignores the non-\ac{LOS} paths.

\acp{GNN} suit this problem because one trained model applies to networks of any size~\cite{Shen:2021}. The bipartite \ac{GNN} of~\cite{Kim:2023} learns beamforming with identical modules at every node, and the \ac{GNN} of~\cite{He:2022} selects the beams and the active links of a device-to-device \ac{mmWave} network whose density differs from the training density. The distributed \ac{GNN} designs for cell-free networks, however, stop short of the beam configuration. They learn the \ac{BS}--\ac{UE} association alone~\cite{Zangooei:2026}, the power allocation with fixed beams~\cite{Tung:2025}, or one precoding coefficient per \ac{BS}--\ac{UE} pair~\cite{Parlier:2024}, which can only scale the interference to the \acp{UE} of other \acp{BS}.
None of these designs selects the association and the analog beams at the \acp{BS} from local \ac{CSI} with a small exchange and a single model for any network size.

\subsection{Contributions}
In this work, we jointly select the serving \acp{BS} and the analog beams of a cell-free MIMO network from the channels estimated at each \ac{BS}, with an exchange much smaller than the channel upload and one trained model that serves any UE positions, network size, and \ac{BS} hardware. We consider a downlink \ac{mmWave} CF-mMIMO network in which the \acp{BS} serve a \ac{UE} with distinct data streams in a non-coherent manner, the analog beams are drawn from \ac{DFT} codebooks, and the power of a \ac{BS} is split equally across its streams. The \ac{CPU} is a coordination node that exchanges information bits with the \acp{BS} after their baseband processing, as the inter-node interfaces of coordinated multipoint and the central unit of virtualized RAN~\cite{3GPP:38.401,ParkEtAlAcceleratingVRANORAN2026} do, and not a fronthaul that carries baseband signals~\cite{Bjornson:2020}. Every result uses the \ac{CSI} that the \acp{BS} estimate from uplink pilots in a \ac{TDD} system, except the ideal perfect-\ac{CSI} benchmark of \secref{sec5D}.
\begin{itemize}[leftmargin=*]
\item
We propose a distributed \ac{GNN} in which each \ac{BS} runs an encoder and a selector on its local \ac{CSI} and nominates beam pairs to the \ac{CPU}, which resolves the conflicts between the \acp{BS}. Instead of their channels, the \acp{BS} exchange column statistics of their beam gains and sparse gain rows of the nominated beams, which avoids the \ac{CSI} upload of a central design. Under one budget that counts the pilots, the backhaul bits under the shared-link model of~\cite{Ito:2024}, and the round-trip latency, this exchange grows with the number of \acp{UE} far more slowly than the upload of the gain matrix of all \acp{BS}.

\item
We propose a refinement stage that lets each \ac{BS} control the interference that it causes to the \acp{UE} of other \acp{BS} without the channels of those \acp{BS}. Each \ac{BS} refines the accepted pairs by a local swap search that weighs the rates of its own streams against the rates of the streams that its leakage reaches, with the interference values that the \ac{CPU} returns. With the refinement, the proposed method attains a higher raw sum rate than the centralized \ac{GNN} on the gain matrix of all \acp{BS}, although each \ac{BS} observes only its own channels.

\item
We train the GNN to imitate an oracle that selects beam pairs by the sum rate and then fine-tune it once with a round-wise objective that matches the nominations of the distributed protocol. A single model trained with 10 BSs and 40 UEs runs without retraining from 5 to 35 BSs. The same model also runs without retraining on networks whose BSs differ in array size and in the number of RF chains.
\end{itemize}

\textit{Notation:}
Bold uppercase and lowercase letters denote matrices and column vectors, and $\bX\herm$, $\bX\tran$, $\bX^{-1}$, $\|\bx\|$, and $\diag(\cdot)$ denote the conjugate transpose, the transpose, the inverse, the Euclidean norm, and a diagonal matrix. The sets $\C$ and $\R$ are the complex and real numbers, $\bI_N$ is the $N \times N$ identity matrix, $|\cX|$ is the cardinality of a set $\cX$, and $\bM[r, c]$, $\bM[r, \cdot]$, and $\bM^{2}$ are the $(r, c)$th entry, the $r$th row, and the element-wise square of a matrix $\bM$. A quantity on the $q$th subcarrier is written $\bX[q]$, $[\cdot;\cdot]$ denotes concatenation, and $\mathrm{j}$ is the imaginary unit.

\section{System model}\label{sec:system}

\label{sec:network}

We consider a downlink cell-free MIMO network with ${B}$ \acp{BS} indexed by ${\cB} = \{1, \dots, {B}\}$ and $K$ \acp{UE} indexed by $\cK = \{1, \dots, K\}$.
Each \ac{BS} has a \ac{UPA} of $\Ntx$ antennas with $\NtxRF$ \ac{RF} chains, and each \ac{UE} a \ac{UPA} of $\Nrx$ antennas with $\NrxRF$ \ac{RF} chains, with $\NtxRF \leq \Ntx$ and $\NrxRF \leq \Nrx$.

Let $N_{{b},u}$ denote the number of data streams from \ac{BS} $b$ to \ac{UE} $u$. When multiple \acp{BS} serve the same \ac{UE}, they transmit distinct data streams in a non-coherent manner, as in non-coherent joint transmission~\cite{Wang:2025}.
\ac{BS} $b$ transmits $N_{b}^{\mathrm{s}} = \sum_{u} N_{b,u} \leq \NtxRF$ streams. \ac{UE} $u$ receives $N_{u}^{\mathrm{s}} = \sum_{b} N_{b,u} \leq \NrxRF$ streams.
The set ${\cB}_{u} = \{{b} \in {\cB} : N_{{b},u} > 0\}$ collects the \acp{BS} associated with \ac{UE} $u$, and the set $\cK_{{b}} = \{u \in \cK : N_{{b},u} > 0\}$ collects the \acp{UE} associated with \ac{BS} $b$.
We assume block fading, in which the channel is constant over a coherence block of duration $T_{\mathrm{coh}}$ and changes independently between blocks.

\subsection{Channel model}\label{sec:channel}

The system operates over an \ac{OFDM} waveform with $N_{\mathrm{sc}}$ subcarriers of spacing $\Delta f$, a \ac{FFT} size $N_{\mathrm{FFT}}$ equal to the smallest power of two greater than $N_{\mathrm{sc}}$, and the sampling rate $f_{\mathrm{s}} = N_{\mathrm{FFT}} \Delta f$, with the values of \tabref{tab:params}. Let $T_{\mathrm{sym}}$ denote the \ac{OFDM} symbol duration and $f_{q}$ the frequency of the $q$th occupied subcarrier for $q = 0, \dots, N_{\mathrm{sc}} - 1$. A cyclic prefix of $N_{\mathrm{CP}}$ samples is appended to each symbol. One \ac{OFDM} symbol thus lasts $T_{\mathrm{sym}} = (N_{\mathrm{FFT}} + N_{\mathrm{CP}})/f_{\mathrm{s}}$.

We consider a \ac{UPA} on the $yz$-plane with $W_{x}$ and $H_{x}$ elements along $y$ and $z$ and $N_{x} = W_{x} H_{x}$ elements in total. Its array response vector for the azimuth angle $\phi$ and the elevation angle $\theta$ is
\begin{align}\label{eq:array}
\ba_{x}(\phi, \theta) = \frac{1}{\sqrt{N_{x}}} \big[ & 1, \dots, e^{\mathrm{j}\pi(w\sin\phi \cos\theta + h\sin\theta)}, \dots, \nonumber \\
& e^{\mathrm{j}\pi((W_{x}-1)\sin\phi \cos\theta + (H_{x}-1)\sin\theta)} \big]\tran,
\end{align}
with $w = 0, \dots, W_{x}-1$, $h = 0, \dots, H_{x}-1$, and $x \in \{\mathrm{TX}, \mathrm{RX}\}$.
The link between \ac{BS} $b$ and \ac{UE} $u$ consists of $N_{p} + 1$ paths, the \ac{LOS} component $\ell = 0$ and the non-\ac{LOS} components $\ell = 1, \dots, N_{p}$. Let $h_{b,u,\ell}$ and $\tau_{b,u,\ell}$ denote the complex gain and the delay of the $\ell$th path, and let $(\phi_{b,u,\ell}^{\mathrm{TX}}, \theta_{b,u,\ell}^{\mathrm{TX}})$ and $(\phi_{b,u,\ell}^{\mathrm{RX}}, \theta_{b,u,\ell}^{\mathrm{RX}})$ denote its azimuth and elevation angles of departure and arrival. Within one coherence block, the channel on the $q$th subcarrier follows the geometric multipath model~\cite{Heath:2017}
\begin{align}\label{eq:channel}
\bH_{{b},u}[q] = \sum_{\ell=0}^{N_{p}} & h_{{b},u,\ell}\, \ba_{\mathrm{RX}}(\phi_{{b},u,\ell}^{\mathrm{RX}}, \theta_{{b},u,\ell}^{\mathrm{RX}}) \nonumber \\
& \times \ba_{\mathrm{TX}}\herm(\phi_{{b},u,\ell}^{\mathrm{TX}}, \theta_{{b},u,\ell}^{\mathrm{TX}})\, e^{-\mathrm{j} 2\pi f_{q} \tau_{{b},u,\ell}}.
\end{align}

Let $\Omega_{b,u}^{(\mathrm{L})}$ and $\Omega_{b,u}^{(\mathrm{N})}$ denote the large-scale gains of the \ac{LOS} and non-\ac{LOS} paths, $U_{b,u}$ a Bernoulli random variable that indicates the existence of the \ac{LOS} component, and $\rho_{b,u,\ell} \sim \mathcal{CN}(0, 1)$ the small-scale gain of the $\ell$th path. The path gains are $h_{b,u,0} = U_{b,u} \sqrt{\Ntx \Nrx \Omega_{b,u}^{(\mathrm{L})}}\, \rho_{b,u,0}$ for the \ac{LOS} path and $h_{b,u,\ell} = \sqrt{\Ntx \Nrx \Omega_{b,u}^{(\mathrm{N})} / N_{p}}\, \rho_{b,u,\ell}$ for the non-\ac{LOS} paths.
The large-scale gains follow the urban microcell street canyon model of~\cite{3GPP:38.901} with the three-dimensional distance $d_{b,u}$, the \ac{LOS} exponent $\beta_{\mathrm{L}} = 2.1$, the optional non-\ac{LOS} exponent $\beta_{\mathrm{N}} = 3.19$, and a shadowing of $4$ and $8.2$ dB, as do the angles and delays of the $N_p$ rays of one cluster. With $d = d_{b,u}$ in meters, the probability that controls $U_{b,u}$ is $P_{\mathrm{LOS}}(d) = 1$ for $d \leq 18$ m and $18/d + e^{-d/36}(1 - 18/d)$ otherwise. We simplify~\cite{3GPP:38.901} by using equal ray powers, the angle scaling factor for four clusters, and the three-dimensional distance in $P_{\mathrm{LOS}}$, and by rescaling the largest delay to $(L_{\mathrm{tap}}-1)/f_{\mathrm{s}} = 252$ ns. The channel thus has at most $L_{\mathrm{tap}} \leq N_{\mathrm{sc}}$ taps.

\subsection{Hybrid BF structure and SINR}\label{sec:hbf}

Let $\bF_{b}^{\mathrm{RF}} \in \C^{\Ntx \times N_{b}^{\mathrm{s}}}$ denote the \ac{RF} \ac{BF} matrix of \ac{BS} $b$, which is common to all subcarriers. Let $\bF_{b}^{\mathrm{BB}}[q] = [\cdots, \bF_{b,u}^{\mathrm{BB}}[q], \cdots]$ denote its baseband \ac{BF} matrix on the $q$th subcarrier. The submatrix $\bF_{b,u}^{\mathrm{BB}}[q] \in \C^{N_{b}^{\mathrm{s}} \times N_{b,u}}$ is applied to the streams of \ac{UE} $u$. The hybrid \ac{BF} matrix on the $q$th subcarrier is $\bF_{{b}}[q] = \bF_{{b}}^{\mathrm{RF}} \bF_{b}^{\mathrm{BB}}[q] \in \C^{\Ntx \times N_{b}^{\mathrm{s}}}$.
Let $\bW_{u}^{\mathrm{RF}} \in \C^{\Nrx \times N_{u}^{\mathrm{s}}}$ denote the \ac{RF} combining matrix of the $u$th \ac{UE} and $\bW_{u}^{\mathrm{BB}}[q] = [\cdots, \bW_{{b},u}^{\mathrm{BB}}[q], \cdots]$ its baseband combining matrix on the $q$th subcarrier, with $\bW_{b,u}^{\mathrm{BB}}[q] \in \C^{N_{u}^{\mathrm{s}} \times N_{b,u}}$. The $u$th \ac{UE} receives its streams through the hybrid combining matrix $\bW_{u}[q] = \bW_{u}^{\mathrm{RF}} \bW_{u}^{\mathrm{BB}}[q] \in \C^{\Nrx \times N_{u}^{\mathrm{s}}}$.
The diagonal matrix $\bP_{b,u} = \diag(p_{b,u,1}, \dots, p_{b,u,N_{b,u}})$ collects the transmission powers allocated by \ac{BS} $b$ to \ac{UE} $u$.

We adopt codebook-based \ac{RF} \ac{BF} to reduce the design complexity and the signaling to the \acp{UE}. For $x \in \{\mathrm{TX}, \mathrm{RX}\}$, the \ac{DFT} codebook matrix $\bA_{x} \in \C^{N_x \times N_x}$~\cite{Sayeed:2002} collects $\ba_x(\phi, \theta)$ of \eqref{eq:array} on all pairs of $W_x$ values of $\sin\phi\cos\theta$ and $H_x$ values of $\sin\theta$ uniformly spaced in $[-1, 1)$. Each entry of $\bA_x$ has modulus $1/\sqrt{N_x}$, as \eqref{eq:p_full_modulus_F} and \eqref{eq:p_full_modulus_W} require.

Let ${\bs}_{{b},u}[q] \in \C^{N_{{b},u} \times 1}$ denote the data symbol vector from \ac{BS} $b$ to \ac{UE} $u$ on the $q$th subcarrier, and $\bn_{u}[q] \sim \mathcal{CN}(0, P_{\mathrm{n}} \bI_{\Nrx})$ the additive noise at \ac{UE} $u$. With the transmit signal $\bz_{b}[q] = \sum_{m \in \cK_{b}} \bF_{b}^{\mathrm{RF}} \bF_{b,m}^{\mathrm{BB}}[q]\, \bP_{b,m}^{1/2} \bs_{b,m}[q]$ of \ac{BS} $b$, the combined received signal of \ac{UE} $u$ on the $q$th subcarrier is
\begin{align}\label{eq:y_k}
\by_{u}[q] = {}& \bW_{u}\herm[q] \Big( \sum_{{b} \in {\cB}_{u}} \bH_{{b},u}[q]\, \bz_{b}[q] \nonumber \\ & + \sum_{{b^{\prime}} \notin {\cB}_{u}} \bH_{{b^{\prime}},u}[q]\, \bz_{b^{\prime}}[q] + \bn_{u}[q] \Big).
\end{align}
Let $P_{\mathrm{BS}}$ denote the maximum transmission power for each \ac{BS}. Because power allocation in the network is a non-convex problem, we set the transmission powers $p_{b,u,n} = P_{\mathrm{BS}} / N_{b}^{\mathrm{s}}$ across the streams of \ac{BS} $b$ and write $p_{b}$ for this power.

Let $\bw_{u,n_{b}}[q]$ denote the column of $\bW_{u}[q]$ that combines the $n$th stream from \ac{BS} $b$, where $n_{b} \in \{1, \dots, N_{u}^{\mathrm{s}}\}$ is the position of that stream among the streams received by \ac{UE} $u$. Let $\bff_{b,u,n}^{\mathrm{BB}}[q]$ denote the $n$th column of $\bF_{b,u}^{\mathrm{BB}}[q]$. From \eqref{eq:y_k}, the \ac{SINR} of the $n$th stream from \ac{BS} $b$ to \ac{UE} $u$ on the $q$th subcarrier is
\begin{align}\label{eq:sinr}
\gamma_{{b},u,n}[q] = \frac{p_{{b}} | \bw_{u,n_{{b}}}\herm[q] \bH_{{b},u}[q] \bF_{{b}}^{\mathrm{RF}} \bff_{{b},u,n}^{\mathrm{BB}}[q] |^{2}}{P^{\mathrm{NI}}_{{b},u,n}[q]}.
\end{align}
The noise-plus-interference power in the denominator and its inter-stream, inter-\ac{UE}, and inter-\ac{BS} interference terms are
\begin{subequations}
\begin{align}
{P^{\mathrm{NI}}_{{b},u,n}[q]} &= {\| \bw_{u,n_{{b}}}[q] \|^{2} P_{\mathrm{n}} + \sum_{x \in \{\mathrm{S}, \mathrm{U}, \mathrm{B}\}} P^{x}_{{b},u,n}[q]}, \\
{P^{\mathrm{S}}_{{b},u,n}[q]} &= {\sum_{n^{\prime} \neq n} p_{{b}} \big| \bw_{u,n_{{b}}}\herm[q] \bH_{{b},u}[q] \bF_{{b}}^{\mathrm{RF}} \bff_{{b},u,n^{\prime}}^{\mathrm{BB}}[q] \big|^{2}}, \\
{P^{\mathrm{U}}_{{b},u,n}[q]} &= {\sum_{\substack{(m,n^{\prime})\\ m \in \cK_{{b}} \setminus \{u\}}} p_{{b}} |} \bw_{u,n_{{b}}}\herm[q] \bH_{{b},u}[q] \bF_{{b}}^{\mathrm{RF}} \bff_{{b},m,n^{\prime}}^{\mathrm{BB}}[q] |^{2}, \\
{P^{\mathrm{B}}_{{b},u,n}[q]} &= {\sum_{\substack{({b^{\prime}},m,n^{\prime})\\ {b^{\prime}} \neq {b}}} p_{{b^{\prime}}} |} \bw_{u,n_{{b}}}\herm[q] \bH_{{b^{\prime}},u}[q] \bF_{{b^{\prime}}}^{\mathrm{RF}} \bff_{{b^{\prime}},m,n^{\prime}}^{\mathrm{BB}}[q] |^{2}.
\end{align}
\end{subequations}
The achievable sum rate averaged over the subcarriers is 
\begin{align}\label{eq:sumrate}
R = \frac{1}{N_{\mathrm{sc}}} \sum_{q=0}^{N_{\mathrm{sc}}-1} \sum_{{b},u,n} \log_{2}\big(1 + \gamma_{{b},u,n}[q]\big).
\end{align}

\subsection{Problem formulation}\label{sec:problem}

The problem is to maximize the sum rate in \eqref{eq:sumrate} over the joint design of the \ac{BS}--\ac{UE} association $\{N_{{b},u}\}$, the \ac{RF} \ac{BF} matrices $\{\bF_{b}^{\mathrm{RF}}, \bW_u^{\mathrm{RF}}\}$, and the baseband \ac{BF} matrices $\{\bF_{b}^{\mathrm{BB}}[q], \bW_u^{\mathrm{BB}}[q]\}_{q=0}^{N_{\mathrm{sc}}-1}$ of each subcarrier as
\begin{subequations}\label{eq:p_full}
\begin{align}
\max & \,\, R, \\
\mathrm{s.t.} &\,\, \textstyle\sum_{u} N_{{b},u} \leq \NtxRF, \;\; \forall {b} \in {\cB}, \label{eq:p_full_tx_budget} \\
&\,\, \textstyle\sum_{{b}} N_{{b},u} \leq \NrxRF, \;\; \forall u \in \cK, \label{eq:p_full_rx_budget} \\
&\,\, {\big|\bF_{b}^{\mathrm{RF}}[a, n]\big|^{2} = 1/\Ntx, \;\; \forall\, a \le \Ntx, \; n \le N_{{b}}^{\mathrm{s}}}, \label{eq:p_full_modulus_F}\\
&\,\, {\big|\bW_u^{\mathrm{RF}}[a, n]\big|^{2} = 1/\Nrx, \;\; \forall\, a \le \Nrx, \; n \le N_{u}^{\mathrm{s}}}. \label{eq:p_full_modulus_W}
\end{align}
\end{subequations}
Because of the combinatorial association constraints \eqref{eq:p_full_tx_budget}--\eqref{eq:p_full_rx_budget} and the unit-modulus analog constraints \eqref{eq:p_full_modulus_F} and \eqref{eq:p_full_modulus_W}, problem~\eqref{eq:p_full} is a mixed-integer non-convex program, which becomes intractable as the network size increases.
With the codebooks of \secref{sec:hbf}, the \ac{RF} \ac{BF} design reduces to selecting beams.
Every active stream is then uniquely identified by an analog beam pair $(r, c)$ 
with $r \in \{0, \dots, {B} \Ntx - 1\}$ and $c \in \{0, \dots, K \Nrx - 1\}$. The pair designates the $(r \bmod \Ntx)$th column $\ba_{r}$ of $\bA_{\mathrm{TX}}$ at \ac{BS} $b(r) = \lfloor r / \Ntx \rfloor + 1$ and the $(c \bmod \Nrx)$th column $\ba_{c}$ of $\bA_{\mathrm{RX}}$ at \ac{UE} $u(c) = \lfloor c / \Nrx \rfloor + 1$.

We collect the gain of each beam pair in the beam-domain gain matrix $\bG \in \R^{{B} \Ntx \times K \Nrx}$ with
\begin{align}\label{eq:G_wb} 
\bG[r, c] = \sqrt{\frac{1}{N_{\mathrm{sc}}} \sum_{q=0}^{N_{\mathrm{sc}}-1} \big| \ba_{c}\herm\, \bH_{b(r), u(c)}[q]\, \ba_{r} \big|^{2}}.
\end{align}
The entry $\bG[r, c]$ is the root-mean-square beam gain across the subcarriers. Its square $\bG^{2}[r, c]$ is the beam pair power averaged over the band, and each pair is chosen once for the whole band because the analog beams are common to all subcarriers.

Let $\cP$ denote a set of selected beam pairs with $|\cP| \leq n_{\mathrm{s}} = \min( B \NtxRF, K \NrxRF)$. Choosing $\cP$ determines $\{N_{b,u}\}$, $\bF_b^{\mathrm{RF}}$, and $\bW_u^{\mathrm{RF}}$. The baseband matrices then follow in closed form from the designs of \secref{sec2F}. The sum rate thus depends on $\cP$ alone.

Let $R(\cP)$ denote the sum rate \eqref{eq:sumrate} evaluated with the analog beam pairs in $\cP$. The surrogate problem is
\begin{subequations}\label{eq:p_reduced}
\begin{align}
\max_{\cP} \quad & R(\cP), \\
\mathrm{s.t.} \quad & {\big|\{(r, c) \in \cP : b(r) = {b}\}\big|} \leq \NtxRF, \;\; \forall {b}, \\
& {\big|\{(r, c) \in \cP : u(c) = u\}\big|} \leq \NrxRF, \;\; \forall u.
\end{align}
\end{subequations}
Problem~\eqref{eq:p_reduced} is a constrained subset selection over the $B \Ntx \times K \Nrx$ beam pairs of $\bG$ without continuous variables.

\subsection{Baseband BF design}\label{sec2F}

On the \ac{BS} side, each \ac{BS} ${b}$ designs its baseband \ac{BF} by the \ac{SLNR} criterion \cite{Sadek:2007} using only its own channels $\{\bH_{{b}, m}[q]\}_{m=1}^{K}$. 
Each pair $(r, c) \in \cP$ corresponds to one stream from \ac{BS} $b(r)$ to \ac{UE} $u(c)$. We denote the $n$th stream from \ac{BS} $b$ to \ac{UE} $u$ by $(b, u, n)$ and write $(r_{b,u,n}, c_{b,u,n})$ for the beam pair in $\cP$ that carries it. Let $\cR_b = \{ r : b(r) = b \}$ denote the row indices of the $\Ntx$ beams of \ac{BS} $b$ and $\cU_u = \{ c : u(c) = u \}$ the column indices of the $\Nrx$ beams of \ac{UE} $u$. The other active streams in the network correspond to the set $\cQ_{b, u, n} = \cP \setminus \{(r_{b,u,n}, c_{b,u,n})\}$.
The leakage-plus-noise covariance and the \ac{SLNR} \ac{BF}  for stream $({b}, u, n)$ on the $q$th subcarrier are
\begin{subequations}\label{eq:slnr_group}
\begin{align}
\bSigma_{{b}, u, n}[q] &= {\sum_{\substack{(r^{\prime}, c^{\prime})\\ \in \cQ_{{b}, u, n}}} \bH_{{b}, u(c^{\prime})}\herm[q]\, \ba_{c^{\prime}} \ba_{c^{\prime}}\herm \bH_{{b}, u(c^{\prime})}[q]} + \frac{P_{\mathrm{n}}}{p_{{b}}}\bI_{\Ntx}, \label{eq:slnr_cov} \\
\bff_{{b}, u, n}^{\mathrm{BB}}[q] &= {\big( (\bF_{b}^{\mathrm{RF}})\herm \bSigma_{{b}, u, n}[q] \bF_{b}^{\mathrm{RF}} \big)^{-1} (\bF_{b}^{\mathrm{RF}})\herm \bH_{{b}, u}\herm[q] \ba_{c_{{b},u,n}}}, \label{eq:slnr}
\end{align}
\end{subequations}
followed by the per-stream normalization $\bff_{{b}, u, n}^{\mathrm{BB}}[q] \leftarrow \bff_{{b}, u, n}^{\mathrm{BB}}[q] / \|\bF_{b}^{\mathrm{RF}} \bff_{{b}, u, n}^{\mathrm{BB}}[q]\|$.

On the \ac{UE} side, each \ac{UE} computes its combiner from downlink pilots, one for each stream $(b^{\prime}, m, n^{\prime})$ with a beam pair in $\cP$. From these pilots, \ac{UE} $u$ obtains the $N_{u}^{\mathrm{s}}$-dimensional post-combining effective channel $\bg_{u}^{(b^{\prime},m,n^{\prime})}[q] = (\bW_u^{\mathrm{RF}})\herm \bH_{b^{\prime}, u}[q] \bF_{b^{\prime}}^{\mathrm{RF}} \bff_{b^{\prime}, m, n^{\prime}}^{\mathrm{BB}}[q]$ of each stream. A DFT code of length $\tau_{\mathrm{dl}} = N_{\mathrm{c}} = 12$ on each subcarrier separates up to $N_{\mathrm{c}}$ streams, and the codes are reused when $|\cP|$ exceeds $N_{\mathrm{c}}$. The \ac{CPU} assigns each stream, in decreasing order of strength, to the code with the smallest mutual contamination, and every \ac{BS} obtains the same assignment from the broadcast of the accepted pairs in \secref{sec4A}. Let $\cT_{(b^{\prime},m,n^{\prime})}$ denote the streams that share the code of stream $(b^{\prime}, m, n^{\prime})$ and $\be_{u}^{(b^{\prime},m,n^{\prime})}[q] \in \C^{N_{u}^{\mathrm{s}}}$ the noise error after averaging over the $\tau_{\mathrm{dl}}$ symbols. Since the code does not separate the streams in $\cT_{(b^{\prime},m,n^{\prime})}$, the per-stream \ac{LS} estimate on the $q$th subcarrier is

\begin{align}\label{eq:heff}
\hat{\bg}_{u}^{({b^{\prime}},m,n^{\prime})}[q] = {}& \bg_{u}^{({b^{\prime}},m,n^{\prime})}[q] + \be_{u}^{({b^{\prime}},m,n^{\prime})}[q] \nonumber \\ & + \sum_{({b^{\prime\prime}},m^{\prime},n^{\prime\prime}) \in \cT_{({b^{\prime}},m,n^{\prime})}}\sqrt{\tfrac{p_{{b^{\prime\prime}}}}{p_{{b^{\prime}}}}}\, \bg_{u}^{({b^{\prime\prime}},m^{\prime},n^{\prime\prime})}[q].
\end{align}

From the $|\cP|$ estimates in \eqref{eq:heff}, \ac{UE} $u$ reconstructs the noise-plus-interference covariance of each stream that it receives as
\begin{align}\label{eq:rnn}
\widetilde{\bR}_{u, n_{b}}[q] = {}& P_{\mathrm{n}} (\bW_u^{\mathrm{RF}})\herm \bW_u^{\mathrm{RF}} \nonumber \\ & + \sum_{\substack{({b^{\prime}},m,n^{\prime})\\ \neq ({b},u,n)}} p_{{b^{\prime}}}\, \hat{\bg}_{u}^{({b^{\prime}},m,n^{\prime})}[q] \big(\hat{\bg}_{u}^{({b^{\prime}},m,n^{\prime})}[q]\big)\herm.
\end{align}
With the covariance $\bTheta_u = \big(P_{\mathrm{n}} / (\tau_{\mathrm{dl}}\, p_{\mathrm{dl}})\big) (\bW_u^{\mathrm{RF}})\herm \bW_u^{\mathrm{RF}}$ of the \ac{LS} error at downlink pilot power $p_{\mathrm{dl}}$ and a small regularizer $\varepsilon$, the robust \ac{LMMSE} combiner is
\begin{align}\label{eq:lmmse}
\bw_{u, n_{b}}^{\mathrm{BB}}[q] = \big( \widetilde{\bR}_{u, n_{b}}[q] + \bTheta_u + \varepsilon {\bI_{N_{u}^{\mathrm{s}}}} \big)^{-1} \hat{\bg}_{u}^{({b},u,n)}[q].
\end{align}
The \ac{LMMSE} step costs the downlink pilot duration $\tau_{\mathrm{dl}}$ and the code index bits in $Q_{\mathrm{ff}}$ but no backhaul signaling. The closed-form designs \eqref{eq:slnr} and \eqref{eq:lmmse} run once per coherence block, and \secref{sec:method} addresses the beam pair selection \eqref{eq:p_reduced}.

\subsection{Uplink channel estimation and capacity-constrained backhaul model}\label{sec:backhaul}

In a \ac{TDD} system, each \ac{BS} estimates its channels from uplink pilots that all \acp{BS} receive simultaneously and obtains the downlink channel by reciprocity. The coherence block of duration $T_{\mathrm{coh}}$ contains $\tau_{\mathrm{c}} = T_{\mathrm{coh}} / T_{\mathrm{sym}}$ \ac{OFDM} symbols, of which $\tau_{\mathrm{p}}$ carry the uplink pilots. To keep $\tau_{\mathrm{p}}$ fixed as $K$ grows, the \acp{UE} send their pilots on disjoint subcarrier combs in groups of at most $8$, which the limited delay spread of the channel allows. With the tones of a comb spaced by $\omega = \lfloor N_{\mathrm{sc}}/L_{\mathrm{tap}} \rfloor = 24 \leq N_{\mathrm{FFT}}/L_{\mathrm{tap}} = 32$ subcarriers and at least $L_{\mathrm{tap}}$ tones per comb, an $L_{\mathrm{tap}}$-tap channel is identified without aliasing. Each \ac{BS} separates the \acp{UE} of a comb by a joint Newtonized orthogonal matching pursuit~\cite{Mamandipoor:2016} over angle and delay, which refines the detected paths off the grid. With $\tau_{\mathrm{p}} = 64$, $8$ \acp{UE} per comb, and a pilot power of $23$ dBm, the median \ac{NMSE} of the link between each \ac{UE} and its strongest \ac{BS} is $-49.0$ dB. Each \ac{BS} reaches the \ac{CPU} over a backhaul link of capacity $C_{\mathrm{B}}$.

After the beam configuration, each \ac{BS} informs every \ac{UE} of its streams. This configuration signaling, which we call the feedforward, carries the indices of the \ac{UE}, the receive beam, and the downlink pilot code. These indices take $Q_{\mathrm{ff}} = \lceil \log_2 K \rceil + \lceil \log_2 \Nrx \rceil + \lceil \log_2 N_{\mathrm{c}} \rceil$ bits per stream. With one bit per subcarrier, the number of \ac{OFDM} symbols occupied by the feedforward is
\begin{align}\label{eq:tau_ff}
\tau_{\mathrm{ff}} = \left\lceil \frac{n_{\mathrm{s}}\, {Q}_{\mathrm{ff}}}{N_{\mathrm{sc}}} \right\rceil
\end{align}
which is one symbol for $B \leq 15$, two for $20 \leq B \leq 30$, and three for $B = 35$ in our settings. The overhead counts in this paper use $n_{\mathrm{s}}$ streams as an upper bound.

Backhaul transfer consumes time within the coherence block. Let ${Q}_{\mathrm{UL}}$ and ${Q}_{\mathrm{DL}}$ denote the per-\ac{BS} bits sent to and received from the \ac{CPU} for the beam configuration of one coherence block.
Since all $B$ \acp{BS} share the backhaul capacity $C_{\mathrm{B}}$~\cite{Ito:2024}, the backhaul transfer takes $t_{\mathrm{bh}} = B (Q_{\mathrm{UL}} + Q_{\mathrm{DL}}) / C_{\mathrm{B}}$.

Each sequential exchange takes a round trip $t_{\mathrm{rt}}$. Let $N_{\mathrm{rt}}$ denote the number of round trips per coherence block, one for a centralized method. The default $t_{\mathrm{rt}} = 50~\mu$s is twice the one-way latency bound of $25~\mu$s in the High25 latency class of the eCPRI fronthaul transport specification~\cite{eCPRI:2018}. We use it only as a reference. We exclude the processing time for all methods.

The effective sum rate is
\begin{align}\label{eq:reff}
R_{\mathrm{eff}} = R \cdot \max\left( 0,\, 1 - \frac{\tau_{\mathrm{p}} + \tau_{\mathrm{dl}} + \tau_{\mathrm{ff}}}{\tau_{\mathrm{c}}} - \frac{t_{\mathrm{bh}} + {N_{\mathrm{rt}}\, t_{\mathrm{rt}}}}{T_{\mathrm{coh}}} \right),
\end{align}
which scales the raw sum rate by the fraction of the coherence block left after the pilots, the feedforward, the backhaul transfer, and the round trips. We call this fraction the multiplier. We use the definition of the effective sum rate throughout the paper to compare the methods on an equal basis.

\section{Bipartite GNN with beam pair selector}\label{sec:method}

In this section, we propose a bipartite \ac{GNN} with an autoregressive selector. The selector selects beam pairs one at a time conditioned on the selected pairs. The \ac{CPU} runs the model on the full $\bG$ in the centralized mode, while each \ac{BS} runs it on its row block in the distributed mode of \secref{sec:distributed}.

\subsection{Sequential selection and oracle search}\label{sec3A}

At each step $t$, let $\cS^{(t)}$ denote the pairs selected in steps $1, \dots, t-1$ and $\cV^{(t)}$ the pairs that are still feasible: the pairs whose transmit beam $r$ and receive beam $c$ do not appear in $\cS^{(t)}$ and whose \ac{BS} $b(r)$ and \ac{UE} $u(c)$ have a remaining \ac{RF} chain. Excluding a used beam keeps the columns of $\bF_b^{\mathrm{RF}}$ distinct, so that the inverse in \eqref{eq:slnr} exists. For a pair set $\cS$, the accumulated interference at the receive beam $c$ is $\eta_{c}(\cS) = \sum_{(r^{\prime}, c^{\prime}) \in \cS,\, c^{\prime} \neq c} p_{b(r^{\prime})} \bG^{2}[r^{\prime}, c]$,
which excludes the signal of the pair that uses $c$. The \ac{SINR} and the rate of the candidate $(r, c)$ are $\gamma_{r, c}^{(t)} = p_{b(r)} \bG^{2}[r, c] / (P_{\mathrm{n}} + \eta_{c}(\cS^{(t)}))$ and $R_{r, c}^{(t)} = \log_{2}(1 + \gamma_{r, c}^{(t)})$. Adding $(r, c)$ also degrades the rates of the pairs already in $\cS^{(t)}$, since beam $r$ leaks power $p_{b(r)} \bG^{2}[r, c^{\prime}]$ into every receive beam $c^{\prime}$ and since the per-stream power of \ac{BS} $b(r)$ decreases by one more stream.

The rate of each pair $(r^{\prime}, c^{\prime}) \in \cS^{(t)}$ changes from $R^{(t)}_{r^{\prime}, c^{\prime}}$ to $\tilde{R}^{(t)}_{r^{\prime}, c^{\prime}}$. The aggregate rate change is
\begin{align}\label{eq:dr}
\Delta_{r, c}^{(t)} = R_{r, c}^{(t)} - \sum_{(r^{\prime}, c^{\prime}) \in \cS^{(t)}} {\big(R^{(t)}_{r^{\prime}, c^{\prime}} - \tilde{R}^{(t)}_{r^{\prime}, c^{\prime}}\big)}.
\end{align}
The selector of \secref{sec3C} uses \eqref{eq:dr} as a score term.

The oracle selects the pair that maximizes the sum rate at each step. Since the sum rate requires \eqref{eq:slnr} and \eqref{eq:lmmse} on every subcarrier while $R^{(t)}_{r,c}$ requires one entry of $\bG$, the oracle evaluates the sum rate only on the list $\cC^{(t)} \subset \cV^{(t)}$ of the $N_{\mathrm{cand}}$ pairs with the largest $R^{(t)}_{r,c}$. With $R(\cS)$ the sum rate \eqref{eq:sumrate} of a pair set $\cS$, it selects $(r_t^{\star}, c_t^{\star}) = \argmax_{(r, c) \in \cC^{(t)}} R(\cS^{(t)} \cup \{(r, c)\})$, stops after three steps without an increase, and keeps the best prefix. A local swap search then replaces a selected pair by one of the $N_{\mathrm{cand}}$ best unselected candidates whenever the sum rate increases, for up to three passes, which gives the label $\cP^{\star}$ with $|\cP^{\star}| \leq n_{\mathrm{s}}$.

\subsection{Bipartite graph representation}\label{sec3B}
Following the bipartite \ac{GNN} of~\cite{Kim:2023}, our nodes are beams rather than antennas and \acp{UE}, and the output is a sequence of selected pairs instead of a continuous beamformer.
We represent the beam-domain gain matrix $\bG$ as a bipartite graph whose $B \Ntx$ transmit-side nodes, indexed by $r$, correspond to the rows of $\bG$ and whose $K \Nrx$ receive-side nodes are indexed by $c$. 
Let $G^{\max} = \max_{r, c} \bG[r, c]$. In the bipartite structure, every transmit-side node is connected to every receive-side node with normalized edge weight $g_{r,c} = \log(1 + \bG[r, c]) / \log(1 + G^{\max})$. Since $\bG$ is an amplitude that includes the path loss, its entries are far below one, and $g_{r,c}$ is close to $\bG[r, c] / G^{\max}$.
We collect these weights in the normalized gain matrix $\widetilde{\bG} \in [0, 1]^{{B} \Ntx \times K \Nrx}$ with $\widetilde{\bG}[r, c] = g_{r, c}$. The \ac{GNN} encoder operates on $\widetilde{\bG}$.

\subsection{GNN encoder architecture}\label{sec3D}

Each node carries a six-dimensional feature derived from $\widetilde{\bG}$. With the mean $\bar{g}$ and the standard deviation $\sigma(\cdot)$ of a row or a column of $\widetilde{\bG}$, the features are
\begin{subequations}\label{eq:node_feat}
\begin{align}
{\bx}^{\mathrm{TX}}_r &= \Big[ \tfrac{r \bmod \Ntx}{\Ntx}, \tfrac{b(r) - 1}{{B} - 1}, g^{\max}_{r,\cdot}, \bar{g}_{r,\cdot}, \sigma(g_{r,\cdot}), g^{\mathrm{rel}}_{r} \Big]\tran, \label{eq:node_feat_tx} \\
{\bx}^{\mathrm{RX}}_c &= \Big[ \tfrac{c \bmod \Nrx}{\Nrx}, \tfrac{u(c) - 1}{K - 1}, g^{\max}_{\cdot,c}, \bar{g}_{\cdot,c}, \sigma(g_{\cdot,c}), g^{\mathrm{rel}}_{c} \Big]\tran, \label{eq:node_feat_rx}
\end{align}
\end{subequations}
where $g^{\max}_{r,\cdot} = \max_c g_{r,c}$ and $g^{\max}_{\cdot,c} = \max_r g_{r,c}$. The last entry compares the beam with the strongest beam of its group, with $g^{\mathrm{rel}}_{r} = g^{\max}_{r,\cdot} / \max_{r^{\prime} \in \cR_{b(r)}} g^{\max}_{r^{\prime},\cdot}$ and $g^{\mathrm{rel}}_{c} = g^{\max}_{\cdot,c} / \max_{c^{\prime} \in \cU_{u(c)}} g^{\max}_{\cdot,c^{\prime}}$.
The first two entries are the normalized indices of the beam and of its \ac{BS} or \ac{UE}. Linear maps $\bLambda_{\mathrm{in}}^{\mathrm{TX}}, \bLambda_{\mathrm{in}}^{\mathrm{RX}} \in \R^{D \times 6}$ give the initial states $\bu_r^{(0)}, \bv_c^{(0)} \in \R^D$.

The encoder stacks $L$ layers with three operations each. Let $\bLambda_{1}$ be a learnable weight matrix, let $\mlp{1}(\cdot), \dots, \mlp{5}(\cdot)$ denote the \acp{MLP} of the encoder, each with \ac{ReLU} activations, and let $\bm_{r, c}$ denote the message that receive beam $c$ sends to transmit beam $r$.

\textit{(i) Cross-type message passing, receive-to-transmit:}
\begin{subequations}\label{eq:msg_rt}
\begin{align}
\bm_{r, c} &= {\relu\big( \bLambda_{1} [\bv_{c};\, g_{r, c}] \big)}, \\
\alpha_{r, c} &= {\frac{\exp(g_{r, c})}{\sum_{c^{\prime}} \exp(g_{r, c^{\prime}})}}, \\
\tilde{\bu}_{r} &= {\sum_{c} \alpha_{r, c}\, \bm_{r, c}}, \\
\bu_{r} &\leftarrow {\mlp{1}([\bu_{r};\, \tilde{\bu}_{r}])}.
\end{align}
\end{subequations}
The attention weight $\alpha_{r,c}$~\cite{Velickovic:2018} depends only on $g_{r,c}$. Since $g_{r,c} \in [0,1]$, the weights differ by at most a factor $e$ across the receive beams, leaving the message $\tilde{\bu}_r$ close to the mean of $\bm_{r,c}$ over $c$. The edge weight enters $\tilde{\bu}_r$ mainly through $\bm_{r,c}$.

\textit{(ii) Cross-type message passing, transmit-to-receive:} the symmetric operation updates $\bv_c$ with $\bLambda_2$ and $\mlp{2}$. The two directions of message passing let $\bu_r$ learn which receive beam direction is strong and $\bv_c$ learn which transmit beam is strong toward it.

\textit{(iii) Intra-group aggregation:} The beams of one \ac{BS} or one \ac{UE} share an \ac{RF} chain budget. With the group averages $\bar{\bu}_{b} = \frac{1}{\Ntx} \sum_{r \in \cR_b} \bu_{r}$ and $\bar{\bv}_{u} = \frac{1}{\Nrx} \sum_{c \in \cU_u} \bv_{c}$, each node is updated with the mean aggregation~\cite{Hamilton:2017} of its group as
\begin{subequations}\label{eq:intra}
\begin{align}
\bu_{r} &\leftarrow {\bu_{r} + \mlp{3}([\bu_{r};\, \bar{\bu}_{b(r)}])}, \\
\bv_{c} &\leftarrow {\bv_{c} + \mlp{4}([\bv_{c};\, \bar{\bv}_{u(c)}])}.
\end{align}
\end{subequations}
Each layer ends with a residual connection and layer normalization~\cite{Ba:2016}, so that $\bu_{r}^{(\ell)} = \layernorm( \bu_{r}^{(\ell-1)} + \bu_{r} )$, where $\layernorm(\cdot)$ standardizes the $D$ entries of its argument to zero mean and unit variance and applies a learned per-entry scale and shift. The states $\bv_{c}^{(\ell)}$ follow in the same way.

Since every training parameter acts on the feature dimension $D$ and none depends on $B \Ntx$ or $K \Nrx$, a single trained model runs on a network of any size $(B, K)$~\cite{Shen:2021,Kim:2023}. The index entries of \eqref{eq:node_feat} stay in $[0, 1]$ but change their spacing with $B$ and $K$. They thus break the permutation equivariance of the encoder, the property that reordering the beams at the input reorders the output embeddings in the same way and leaves the selected pairs unchanged~\cite{Shen:2021}. \secref{sec5C} shows that the same model keeps its gain up to $(35, 105)$.

\subsection{Autoregressive beam pair selector}\label{sec3C}

The selector produces a softmax over the scores $s^{(t)}_{r,c}$ of the pairs in $\cV^{(t)}$. Let $\bu_r, \bv_c \in \R^D$ denote the embeddings of the transmit beam $r$ and the receive beam $c$ from the encoder of \secref{sec3D}, $\bLambda_{3}, \bLambda_{4} \in \R^{D \times D}$ learnable projections, and $\lambda_{g} > 0$ a learnable scalar. The graph context of $(r, c)$ is $z_{r, c} = (\bLambda_{3} \bu_{r})\tran (\bLambda_{4} \bv_{c}) / \sqrt{D} + \lambda_{g} g_{r, c}$,
where the term $\lambda_{g} g_{r, c}$ adds the edge weight as a skip connection.
Two \acp{MLP} output $\zeta^{(t)}_{r}$ and $\psi^{(t)}_{c}$ from the remaining \ac{RF} chains of \ac{BS} $b(r)$ and of \ac{UE} $u(c)$, the second also from $\eta_{c}(\cS^{(t)})$. They lower the scores of nodes with few remaining \ac{RF} chains and of receive beams with high interference. With learnable positive scalars $\lambda_{1}$ and $\lambda_{2}$, the score of $(r, c) \in \cV^{(t)}$ is $s^{(t)}_{r, c} = \lambda_{1} \Delta_{r, c}^{(t)} + \lambda_{2} z_{r, c} + \zeta^{(t)}_{r} + \psi^{(t)}_{c}$.

At each step $t$, the selector computes $s^{(t)}_{r,c}$ for every $(r, c) \in \cV^{(t)}$ and selects the per-step winner $(\hat{r}_t, \hat{c}_t) = \argmax_{(r, c) \in \cV^{(t)}} s^{(t)}_{r, c}$, which agrees with the softmax ranking. The state becomes $\cS^{(t+1)} = \cS^{(t)} \cup \{(\hat{r}_t, \hat{c}_t)\}$.
The \ac{RF} chain budgets of \ac{BS} $b(\hat{r}_t)$ and \ac{UE} $u(\hat{c}_t)$ then decrease by one, and the selector stops when $\cV^{(t)} = \emptyset$, without the rate-based stopping rule of the oracle.

\subsection{Supervised training on oracle labels}\label{sec3E}

The \ac{GNN} approximates the oracle without designing the baseband \ac{BF}s for each candidate and needs only $\bG$ instead of the full \ac{CSI}. Let $\pi(r, c \mid \cS^{(t)}, \bG)$ denote the probability that the \ac{GNN} assigns to the pair $(r, c)$ at step $t$. We sort the label pairs by their marginal contribution to the sum rate and write $(r_t^{\star}, c_t^{\star})$ for the $t$th pair. The first training stage runs the model in the centralized mode with the first $t-1$ label pairs as $\cS^{(t)}$ and the loss $\cL_{\mathrm{cen}} = -\sum_{t=1}^{|\cP^{\star}|} \log \pi(r_t^{\star}, c_t^{\star} \mid \cS^{(t)}, \bG)$.
This model is the centralized \ac{GNN} of \secref{sec:results}, and \secref{sec4A} fine-tunes it for the distributed protocol.

\section{Distributed inference and backhaul overhead}\label{sec:distributed}
In this section, we propose a protocol that runs the model at the \acp{BS}. We then count the bits and the round trips of each method.
\subsection{Distributed inference protocol}\label{sec4A}
In the distributed mode, \ac{BS} $b$ computes only $\bG[\cR_b, \cdot]$ from its local \ac{CSI} and runs the encoder and the selector on it. One coherence block uses five round trips, which we index by $\nu = 1, \dots, 5$. The first round trip exchanges the column statistics. The next two carry the selection, and the last two the refinement.

\subsubsection{Column statistics and dominant receive-beam set}
In the first round trip, each \ac{BS} uploads the largest entry, the sum, and the sum of squares of its block of $\bG$ in every column, each quantized with $Q_{\mathrm{s}}$ bits on a logarithmic scale. The \ac{CPU} returns the column maxima, the means, and the standard deviations over all \acp{BS}. The column maxima also give $G^{\max}$. Each \ac{BS} divides the returned statistics by $G^{\max}$, which gives the receive-side features of the centralized \ac{GNN} up to the quantization and the approximation $g_{r,c} \approx \bG[r, c] / G^{\max}$ of \secref{sec3B}.
With a threshold $\vartheta \in (0, 1]$, the dominant receive-beam set of \ac{BS} $b$ is $\cD_b = \{ c : \max_{r \in \cR_b} \bG[r, c] \ge \vartheta \max_{r} \bG[r, c] \}$.
\ac{BS} $b$ nominates pairs only on $\cD_b$. \ac{BS} $b$ tracks the interference on the beams in $\cD_b$ and on the receive beams of all selected streams, whose indices every \ac{BS} learns from the broadcast of $\cA^{(\nu)}$ and of the accepted changes. We say that it follows these beams and denote them by $\cO_b \supseteq \cD_b$. The \ac{CPU} returns interference values to \ac{BS} $b$ only on $\cO_b$.

\subsubsection{Distributed encoder}
The masked normalized gain matrix of \ac{BS} $b$ is $\widetilde{\bG}^{(b)}$ with $\widetilde{\bG}^{(b)}[r, c] = g_{r, c}$ for $r \in \cR_b$ and $-\infty$ otherwise.
The mask removes the rows of the other \acp{BS} from \eqref{eq:msg_rt}. Each \ac{BS} runs the $L$ layers on its own block as
\begin{align}\label{eq:enc_layer}
\{ \bu_r^{(\ell)} \}_{r \in {\cR}_{b}}, \{ \bv_c^{(\ell, {b})} \}_{c} = \mathrm{Layer}\big( & \{ \bu_r^{(\ell-1)} \}_{r \in {\cR}_{b}}, \nonumber \\
& \{ \bv_c^{(\ell-1, {b})} \}_{c}, \widetilde{\bG}^{({b})} \big),
\end{align}
for $\ell = 1, \dots, L$. No embedding is exchanged between the layers. The \acp{BS} thus interact in the encoder only through the column statistics.

The fine-tuned model adds a per-\ac{UE} combining step so that the score of each receive beam reflects the other beams of the same \ac{UE}. For each \ac{UE} $u$ with a beam in $\cD_b$, \ac{BS} $b$ averages its embeddings over the beams of the \ac{UE} and combines the average with each beam embedding as
\begin{subequations}\label{eq:rx_ue}
\begin{align}
\tilde{\bv}_u^{({b})} &= \frac{1}{\Nrx} \sum_{c \in \cU_u} \bv_c^{(L, {b})}, \\
\bv_c^{(L, {b})} &\leftarrow \mlp{5}\big( [\, \bv_c^{(L, {b})} ;\, \tilde{\bv}_{u(c)}^{({b})} \,] \big).
\end{align}
\end{subequations}
This step exchanges no bits. The fine-tuning instead uses the average over all \acp{BS} that follow the beams of the \ac{UE}. Sharing that average at deployment costs extra bits and lowers the effective sum rate (\secref{sec5D}).

\subsubsection{Selection stage}
To avoid the $n_{\mathrm{s}}$ round trips of a serial selector, each \ac{BS} nominates up to $N_{\mathrm{nom}} = 2$ pairs in round trip $2$ and pairs for all of its remaining \ac{RF} chains in round trip $3$. In round trip $\nu \in \{2, 3\}$, \ac{BS} $b$ nominates the pair $(r_b^{(\nu)}, c_b^{(\nu)}) = \argmax_{r \in \cR_b,\, c \in \cD_b,\, (r,c) \in \cV^{(\nu)}} s_{r, c}^{(\nu)}$.
The \ac{BS} then masks the row and the column of that pair and nominates its next pair from the same scores. For each nomination $(r, c)$, it uploads the index, the score, and the row $\bG^{2}[r, \cdot]$ in a sparse form. The sparse row keeps the entries within $40$ dB of their column maxima with $Q_{\mathrm{g}}$ bits each and replaces the other entries by their mean. We denote the row restored at the \ac{CPU} by $\hat{\bG}^{2}[r, \cdot]$. Nominations conflict when they share a receive beam or exceed the remaining \ac{RF} chains of a \ac{UE}. The \ac{CPU} accepts the highest score among conflicting nominations and every nomination without a conflict. Let $\cA^{(\nu)}$ denote the accepted pairs.
The \ac{CPU} broadcasts the indices of the pairs in $\cA^{(\nu)}$. For every selected pair $(r, c)$, it also returns the signal power $s_c = p_{b(r)} \hat{\bG}^{2}[r, c]$ and the interference $\eta_c(\cA_{b(r)})$ of its serving \ac{BS}, where $\cA = \cA^{(2)} \cup \dots \cup \cA^{(\nu)}$ collects the accepted pairs. On the beams in $\cO_b$, the \ac{CPU} returns the accumulated interference $\eta_c\big(\cA^{(2)} \cup \dots \cup \cA^{(\nu)}\big), c \in \cO_{b}.$
In the protocol, every $\eta_c(\cdot)$ uses the restored rows $\hat{\bG}^{2}$ in place of $\bG^{2}$. With these values, each \ac{BS} evaluates \eqref{eq:dr} for the streams of other \acp{BS}. A rejected \ac{BS} nominates again in round trip $3$. After round trip $3$, each \ac{BS} has won at most $\NtxRF$ times.

\subsubsection{Round-wise fine-tuning}
Since the selection rounds differ from the serial selector of the first training stage in \secref{sec3E}, we fine-tune the model once in the distributed mode. For a pair set $\cS$, let $\cS_b$ denote the pairs of \ac{BS} $b$, so that $\cP^{\star}_{b}$ holds the label pairs of \ac{BS} $b$ in the order of \secref{sec3E}. Round $j \in \{1, \dots, J\}$ targets its $((j-1) N_{\mathrm{nom}} + 1)$th to $(j N_{\mathrm{nom}})$th pairs, which we denote by $\cP^{\star}_{b,j}$. Each round $j$ mimics one nomination round trip of the selection stage. Let $J = \max_{b} \lceil |\cP^{\star}_{b}| / N_{\mathrm{nom}} \rceil$, let $\cS^{(j)}$ denote the pairs committed before round $j$, and let $\pi^{(b)}(r, c \mid \cS^{(j)}, \bG)$ denote the softmax over the feasible pairs of \ac{BS} $b$. The fine-tuning loss is
\begin{align}\label{eq:loss_ft}
{\cL_{\mathrm{ft}} = -\frac{\sum_{j=1}^{J} w_j \sum_{{b} \in {\cB}} \sum_{(r, c) \in \cP^{\star}_{{b},j}} \log \pi^{({b})}(r, c \mid \cS^{(j)}, \bG)}{\sum_{j=1}^{J} w_j},}
\end{align}
with $w_j = 1 + (j-1)/J$.
Within a round, each target masks its row, its column, and the receive beams of a \ac{UE} without a remaining \ac{RF} chain. At the end of the round, the targets are committed. Of two targets on one receive beam, only the first is kept. The fine-tuning uses the masked encoder of \eqref{eq:enc_layer} and the rounds of \eqref{eq:loss_ft}, without quantization and with the per-\ac{UE} combining step averaged over the \acp{BS}. The selection stage then uses the fine-tuned model.

\subsubsection{Refinement stage}
Each \ac{BS} nominates its pairs before it knows the choices of the other \acp{BS} in the same round. Starting from the selected pair set $\widehat{\cP} = \cA^{(2)} \cup \cA^{(3)}$, the refinement stage corrects these pairs by a local swap search at each \ac{BS}, without a learned component.

Let $\cF$ denote a set of eight subcarriers. \ac{BS} $b$ evaluates a change of its pairs in a pair set $\cP$ by the utility
\begin{align}\label{eq:util}
{U_b(\cP)} = {}& {\frac{1}{|\cF|} \sum_{q \in \cF} \sum_{u \in \cK_b} \sum_{n=1}^{N_{b,u}} \log_{2}\big(1 + \tilde{\gamma}_{b,u,n}[q]\big)} \nonumber \\ & {+ \sum_{\substack{(r^{\prime},c^{\prime}) \in \cP, b(r^{\prime}) \neq b}} \log_{2}\big(1 + \bar{\gamma}_{b,c^{\prime}}\big),}
\end{align}
where $\cK_b$ and $N_{b,u}$ follow $\cP$. With the effective gain $\chi_{c}^{(u^{\prime},n^{\prime})}[q] = \ba_c\herm \bH_{b,u(c)}[q] \bF_b^{\mathrm{RF}} \bff_{b,u^{\prime},n^{\prime}}^{\mathrm{BB}}[q]$ from stream $(b, u^{\prime}, n^{\prime})$ to a receive beam $c$, the \ac{SINR} of the own stream $(b, u, n)$ on its receive beam $c = c_{b,u,n}$, the leakage of \ac{BS} $b$ into a receive beam $c$, and the \ac{SINR} of the stream of another \ac{BS} on $c^{\prime}$ are
\begin{subequations}\label{eq:util_terms}
\begin{align}
{\tilde{\gamma}_{b,u,n}[q]} &= {\frac{p_b |\chi_{c}^{(u,n)}[q]|^2}{P_{\mathrm{n}} + \sum_{\substack{(u^{\prime},n^{\prime})\\ \neq (u,n)}} p_b |\chi_{c}^{(u^{\prime},n^{\prime})}[q]|^2 + \eta_{c}(\cP \setminus \cP_b)},} \label{eq:own_sinr} \\
{\ell_{b,c}(\cP)} &= {\frac{1}{|\cF|} \sum_{q \in \cF} \sum_{u^{\prime} \in \cK_b} \sum_{n^{\prime}=1}^{N_{b,u^{\prime}}} p_b |\chi_{c}^{(u^{\prime},n^{\prime})}[q]|^2,} \label{eq:leak} \\
{\bar{\gamma}_{b,c^{\prime}}} &= {\frac{s_{c^{\prime}}}{P_{\mathrm{n}} + \eta_{c^{\prime}}(\cP \setminus \cP_b \setminus \cP_{b(r^{\prime})}) + \ell_{b,c^{\prime}}(\cP)}.} \label{eq:victim_sinr}
\end{align}
\end{subequations}
\ac{BS} $b$ computes $\tilde{\gamma}_{b,u,n}[q]$ and $\ell_{b,c}(\cP)$ from its local \ac{CSI}. It takes the other terms from the gain-based values that the \ac{CPU} returns. The interference among the streams of the serving \ac{BS} $b(r^{\prime})$ is omitted in \eqref{eq:victim_sinr}, since that \ac{BS} reduces it by \eqref{eq:slnr} with its own \ac{CSI}. A similar payoff drives the centralized user and beam selection of~\cite{Singh:2025}.

In round trips $4$ and $5$, each \ac{BS} performs the receive-beam swap. For the set $\cS$ of pairs that a change keeps, the candidate list $\cC_b(\cS)$ holds the $N^{\mathrm{rx}}_{\mathrm{cand}}$ pairs of its block with the largest gains whose receive beam in $\cO_b$ is unselected and whose transmit beam and \ac{UE} \ac{RF} chain are free in $\cS$. Starting from $\cP^{(0)} = \cP$, \ac{BS} $b$ builds a chain of changes by best improvement as
\begin{align}\label{eq:chain}
{\cP^{(i)} = \argmax_{\cP^{\prime} \in \cM_b(\cP^{(i-1)})} U_b(\cP^{\prime}),}
\end{align}
where $\cM_b(\cP)$ collects the sets $\cS \cup \{(\tilde{r},\tilde{c})\}$ with $(\tilde{r},\tilde{c}) \in \cC_b(\cS)$. A replacement of $(r,c) \in \cP_b$ keeps $\cS = \cP \setminus \{(r,c)\}$, and an addition on an unused \ac{RF} chain keeps $\cS = \cP$ and lowers $p_b$. The chain grows while $U_b$ increases, up to two replacements and one addition per unused \ac{RF} chain.

For each change, \ac{BS} $b$ uploads the stream index, the new pair, the increase of $U_b$, and the sparse row of a new transmit beam. The \ac{CPU} sorts the chains by the increase of their first change and accepts each chain up to its first conflict, a used receive beam or a \ac{UE} without a remaining \ac{RF} chain. It then broadcasts the accepted changes and returns $\eta_c(\cA)$ on $\cO_b$ and the values of the changed streams.

After round trip $5$, each \ac{BS} performs the transmit-beam swap without any exchange. For each stream $(r, c)$, it sets
\begin{align}\label{eq:txswap}
{r \leftarrow \argmax_{\tilde{r} \in \cC_{b,c}(\cP) \cup \{r\}} U_b\big( (\cP \setminus \{(r,c)\}) \cup \{(\tilde{r}, c)\} \big),}
\end{align}
where the candidate list $\cC_{b,c}(\cP)$ holds the $N^{\mathrm{tx}}_{\mathrm{cand}}$ beams of \ac{BS} $b$ with the largest gains on $c$ that carry no stream of \ac{BS} $b$ in $\cP$. The \ac{BS} stops after a pass without a change or after $N_{\mathrm{it}}$ passes. The \acp{BS} swap at the same time with the values of the last return, so that no \ac{BS} sees the transmit-beam changes of the others. Each \ac{BS} then designs its baseband \ac{BF} by \eqref{eq:slnr}, and each \ac{UE} its combiner by \eqref{eq:lmmse}. Every accepted change increases the utility of the \ac{BS} that proposes it. Since the utility counts the other streams with gain-based values and omits the interference within their \acp{BS}, it approximates, rather than equals, the part of the sum rate that \ac{BS} $b$ affects.

\subsection{Backhaul overhead analysis}\label{sec4B}

Let $C = K \Nrx$ denote the number of receive beams, $Q_{\mathrm{g}}$ the bits per gain entry, and $\kappa = \lceil \log_2 (B \Ntx) \rceil + \lceil \log_2 C \rceil$ the bits that index a pair. \tabref{tab:breakdown} lists the round trips and the backhaul transfer time of every method that uses the backhaul at run time.

\subsubsection{Centralized methods with gain-matrix upload}
The centralized \ac{GNN} and the Greedy baseline~\cite{Park:2019} upload the row blocks of $\bG$. A dense upload costs $Q^{\mathrm{cen}}_{\mathrm{UL}} = C \Ntx Q_{\mathrm{g}}$ bits per \ac{BS}, while the download of $Q^{\mathrm{cen}}_{\mathrm{DL}} = n_{\mathrm{s}} \kappa$ bits returns the selected pairs. Since the beam-domain matrix is sparse, a sparse upload sends only a set $\cE_b$ of entries with $Q_{\mathrm{g}}$ bits each. The positions take a bitmap or an index list, whichever is shorter. The upload is
\begin{align}\label{eq:BG_sp}
{Q}^{\mathrm{sp}}_{\mathrm{UL}} = |\cE_{b}|\, Q_{\mathrm{g}} + \min\big( C \Ntx,\, |\cE_{b}| \lceil \log_2 (C \Ntx) \rceil \big).
\end{align}

Both sparse baselines follow the same rule. Each \ac{BS} keeps either a fixed fraction of the largest entries of its row block or, in each column of the block, the entries within a power threshold of the column maximum. Among the fractions $5$, $10$, $20$, and $30\%$ and the thresholds $3$, $6$, $10$, and $20$ dB, each method uses at every network size the setting that maximizes its effective sum rate at $(10, 40)$ with $C_{\mathrm{B}} = 5$ Gbps. These baselines may therefore gain from a sparser setting at low $C_{\mathrm{B}}$ or at large $(B, K)$. \tabref{tab:params} lists the chosen settings. Both methods use $N_{\mathrm{rt}} = 1$.
\subsubsection{Proposed distributed GNN}
The proposed exchange follows the five round trips of \secref{sec4A}. Let $Q_{\mathrm{s}}$ denote the bits per column statistic and $Q_{\mathrm{sw}} = \lceil \log_2 (\Ntx C) \rceil$ the bits that index a pair within one \ac{BS}. Like \eqref{eq:BG_sp}, a sparse row $r$ with the kept entries $\cE_r$ costs $Q_r = (|\cE_r| + 1) Q_{\mathrm{g}} + \min(C, |\cE_r| \lceil \log_2 C \rceil)$ bits, where the extra $Q_{\mathrm{g}}$ bits carry the mean that replaces the dropped entries. Let $\cR^{\mathrm{up}}_b$ denote the rows that \ac{BS} $b$ uploads, $n_b^{\mathrm{nom}}$ its nominations, and $n_b^{\mathrm{sw}}$ its proposed changes in the refinement. In round trip $\nu$, let $\cO_b^{(\nu)}$ denote the beams that \ac{BS} $b$ follows and $n_{\mathrm{ret}}^{(\nu)}$ the streams whose values the \ac{CPU} returns. With $n^{\mathrm{acc}}$ accepted changes in the network, the exchange of \ac{BS} $b$ is
\begin{subequations}\label{eq:bul_prop}
\begin{align}
Q^{\mathrm{prop}}_{\mathrm{UL}} &= 3 C Q_{\mathrm{s}} + n_b^{\mathrm{nom}} \big( \kappa + Q_{\mathrm{g}} \big) + \sum_{r \in \cR^{\mathrm{up}}_b} {Q_r} \nonumber \\
&\quad + n_b^{\mathrm{sw}} \big( \lceil \log_2 \NtxRF \rceil + Q_{\mathrm{sw}} + 6 \big), \\
Q^{\mathrm{prop}}_{\mathrm{DL}} &= 3 C Q_{\mathrm{s}} + {\sum_{\nu=2}^{5} \big( |\cO_b^{(\nu)}| + 2 n_{\mathrm{ret}}^{(\nu)} \big)} Q_{\mathrm{g}} + |\widehat{\cP}| \kappa \nonumber \\
&\quad + n^{\mathrm{acc}} \big( \lceil \log_2 B \rceil + \lceil \log_2 \NtxRF \rceil + Q_{\mathrm{sw}} \big).
\end{align}
\end{subequations}%
In \eqref{eq:bul_prop}, the first terms count the column statistics, and the download also counts the interference on the followed beams, the two values of each returned stream, and the broadcast indices. The count uses $Q_{\mathrm{s}} = 4$ and $Q_{\mathrm{g}} = 8$ bits, while the simulation quantizes each uploaded gain of the selection to $6$ bits on a logarithmic scale.
A sparse row keeps about $40\%$ of its entries at $(10, 40)$ and $24\%$ at $(35, 105)$, where the exchange of all \acp{BS} is $142$ and $1262$ kbit per block, or $0.87\%$ and $7.7\%$ of the block. Every term is at most linear in $C$ for fixed $B$ and \ac{RF} chain budgets, so the exchange is linear in $K$ like the dense upload but amounts to $0.17\times$ of it.

\subsubsection{Distributed methods without inter-\ac{BS} \ac{CSI} exchange}
Local \ac{BSUA} is the association stage of~\cite{Xin:2026}, which we run in the synchronous model of \secref{sec:system} without its per-beam timing advance. Each \ac{BS} selects on its own row block and reports only its pairs to the \ac{CPU} for the pilot code assignment. The exchange is $Q^{\mathrm{bsua}}_{\mathrm{UL}} = n_{\mathrm{s}} \kappa / B$, $Q^{\mathrm{bsua}}_{\mathrm{DL}} = 0$, and $N_{\mathrm{rt}} = 1$.
The optimal linear precoding \ac{GNN} (OLP-\ac{GNN}) of~\cite{Parlier:2024} uploads three real features per \ac{BS}--\ac{UE} pair, the logarithms of the largest and the mean singular values and a phase. The \ac{CPU} returns one complex coefficient per pair and the selected pairs. With $Q_{\mathrm{d}}$ bits per value, the exchange is $Q^{\mathrm{olp}}_{\mathrm{UL}} = 3 K Q_{\mathrm{d}}$ and $Q^{\mathrm{olp}}_{\mathrm{DL}} = 2 K Q_{\mathrm{d}} + n_{\mathrm{s}} \kappa$ with $N_{\mathrm{rt}} = 1$. The \ac{MAPPO} baseline exchanges nothing at run time and has $N_{\mathrm{rt}} = 0$.

\section{Simulation results}\label{sec:results}

\subsection{Simulation setup and baselines}\label{sec5A}

In each network realization, the \acp{BS} and \acp{UE} form a binomial point process with fixed numbers in a rhombus of side $95$ m with interior angles of $60^{\circ}$ and $120^{\circ}$, which represents one $120^{\circ}$ sector of a hexagonal cell. With heights of $10$ m for the \acp{BS} and $2$ m for the \acp{UE}, the three-dimensional distance is at least $8$ m. The numerology follows 3GPP New Radio in frequency range 2~\cite{3GPP:38.211}. We set $C_{\mathrm{B}} = 5$ Gbps, the rate of 5GBASE-T Ethernet~\cite{IEEE:802.3bz}, and sweep $C_{\mathrm{B}}$ from $1$ to $50$ Gbps in \secref{sec5D}.

Assuming a \ac{UE} speed of $v_{\mathrm{UE}} = 5$ km/h, the coherence time follows the Jakes model relation $T_{\mathrm{coh}} = 0.423\, c_0 / (f_c v_{\mathrm{UE}})$, where $c_0$ is the speed of light, yielding $T_{\mathrm{coh}} = 3.26$ ms. All methods design their beams and \ac{BF} from the estimated \ac{CSI}. We evaluate \eqref{eq:sumrate} on the true channel. Each point averages $100$ network realizations shared by all methods, except OLP-\ac{GNN} with $50$ realizations and \ac{MAPPO} with $30$ realizations. At every network size, the $95\%$ \ac{CI} of the per-realization ratio between the proposed method and Greedy with sparse upload lies above one.

The oracle labels $2{,}800$ network realizations at $(10, 40)$ from the true channel with $N_{\mathrm{cand}}$ and the transmission powers of \tabref{tab:params}, of which $280$ are held out. The centralized training runs the Adam optimizer~\cite{Kingma:2015} for $120$ epochs with a batch size of $16$ and a cosine learning rate from $10^{-3}$ to $10^{-5}$ over $100$ epochs, and we use epoch $60$, the best on $24$ held-out realizations. On the other $256$, the model attains $208.9$ bps/Hz against $229.9$ bps/Hz for the oracle and $167.0$ bps/Hz for Greedy. The fine-tuning runs Adam for $20$ epochs with a cosine learning rate from $3 \times 10^{-4}$ to $3 \times 10^{-6}$ and gradient clipping at $1.0$. The label generation took $24.2$ h on $24$ processor cores, and the two training stages took $6.3$ h and $88$ min on one NVIDIA GeForce RTX 5080.

\begin{table*}[t!]

\centering
\caption{Default simulation parameters at $28$ GHz. The angle spreads, the delay spread, and the delay scaling follow the 3GPP UMi street canyon model~\cite{3GPP:38.901}.}
\label{tab:params}
\footnotesize
\begin{tabular}{@{} l l @{\hspace{1.2em}} l l @{}}
\toprule
Parameter & Value & Parameter & Value \\
\midrule
Carrier frequency $f_{c}$, bandwidth & $28$ GHz, $100$ MHz & Antennas $\Ntx$, $\Nrx$ & $64$ ($8 \times 8$), $4$ ($2 \times 2$) \\
Sampling rate $f_{\mathrm{s}}$, subcarrier spacing $\Delta f$ & $122.88$ MHz, $120$ kHz & \ac{RF} chains $\NtxRF$, $\NrxRF$ & $4$, $2$ \\
$N_{\mathrm{sc}}$, $N_{\mathrm{FFT}}$, $N_{\mathrm{CP}}$ & $792$, $1024$, $72$ & $P_{\mathrm{BS}}$, uplink pilot power, $p_{\mathrm{dl}}$ & $30$ dBm, $23$ dBm, $p_{b}$ \\
Symbol duration $T_{\mathrm{sym}}$, $T_{\mathrm{coh}}$ & $8.919$ $\mu$s, $3.26$ ms & Noise figure, $P_{\mathrm{n}}$ & $8$ dB, $-85.1$ dBm \\
$L_{\mathrm{tap}}$, $N_{p}$ & $32$, $8$ & $\tau_{\mathrm{p}}$, \acp{UE} per comb, $\omega$ & $64$, $8$, $24$ \\
Path loss at $1$ m, $\beta_{\mathrm{L}}$, $\beta_{\mathrm{N}}$ & $61.34$ dB, $2.1$, $3.19$ & $N_{\mathrm{c}}$, $\tau_{\mathrm{dl}}$, ${Q}_{\mathrm{ff}}$ & $12$, $12$ symbols, $12$--$13$ bits \\
$C_{\mathrm{B}}$, $t_{\mathrm{rt}}$ & $5$ Gbps (shared), $50$ $\mu$s & $Q_{\mathrm{g}}$, $Q_{\mathrm{s}}$, $Q_{\mathrm{d}}$ & $8$, $4$, $16$ bits \\
Dominant set threshold $\vartheta$, $N_{\mathrm{nom}}$ & $0.5$ ($-6$ dB), $2$ & $D$, $L$, $N_{\mathrm{cand}}$ & $64$, $3$, $15$ \\
Sparse setting, Cen. \ac{GNN} / Greedy & top $20\%$ of row block / $3$ dB & Training $({B}, K)$, realizations & $(10, 40)$, $2{,}800$ \\
Refinement $N^{\mathrm{rx}}_{\mathrm{cand}}$, $N^{\mathrm{tx}}_{\mathrm{cand}}$, $N_{\mathrm{it}}$ & $96$, $32$, $5$ & Training powers & $10$, $15$, $22$, $30$, $37$, $40$ dBm \\
\bottomrule
\end{tabular}

\end{table*}
All methods use the same \ac{RF} chain budgets. The hybrid methods use \eqref{eq:slnr} and \eqref{eq:lmmse} unless stated otherwise.

\begin{itemize}[leftmargin=*]
\item \textit{Distributed \ac{GNN} (proposed)}: the protocol of \secref{sec4A} with $N_{\mathrm{rt}} = 5$.

\item \textit{Centralized \ac{GNN}}: the model of the first training stage at the \ac{CPU} on the dense $\bG$, with the same architecture and labels as the proposed method. \textit{Centralized \ac{GNN} with sparse upload} applies the same model to the sparse upload of \secref{sec4B}.

\item \textit{Greedy}~\cite{Park:2019}: the greedy selection of our earlier work at the \ac{CPU} on the dense $\bG$. It sets to zero the entries below $\gamma_0 \Gamma_c$ with $\Gamma_{c} = \max_{r^{\prime}} \bG^{2}[r^{\prime}, c]$ and $\gamma_0 = -8$ dB and repeatedly selects the pair with the largest $\log_{2}\big( 1 + p \bG^{2}[r, c] / (P_{\mathrm{n}} + \gamma_0 p ({B} \NtxRF - 1) \Gamma_{c}) \big)$, where $p = P_{\mathrm{BS}} / \NtxRF$. After each selection, it removes the rows and the columns with a nonzero entry in the selected column and row and the blocks of a \ac{BS} or a \ac{UE} without a remaining \ac{RF} chain. Unlike~\cite{Park:2019}, which truncates each link to its strongest entries for limited user feedback, each \ac{BS} uploads its full row block. \textit{Greedy with sparse upload} applies the same method to the sparse upload of \secref{sec4B}.

\item \textit{\kimname{} with sparse upload}~\cite{Kim:2023m}: the matching-based beam selection of~\cite{Kim:2023m} at the \ac{CPU}, an extended deferred acceptance between the beams and the \acp{UE}, on the same sparse upload as Greedy. Each \ac{UE} receives at most $\NrxRF$ streams on distinct receive beams, with \eqref{eq:slnr} and \eqref{eq:lmmse}.

\item \textit{Local \ac{BSUA}}~\cite{Xin:2026}: each \ac{BS} serves the $\NtxRF$ \acp{UE} with the largest $G^{\max}_{b,u} = \max_{r \in \cR_b,\, u(c) = u} \bG[r, c]$ on the corresponding beam pairs, with local partial \ac{MMSE} precoding and one virtual user per receive beam. As in~\cite{Xin:2026}, several \acp{BS} may serve a \ac{UE} by coherent joint transmission, and we do not charge the data sharing and phase synchronization that this requires.

\item \textit{OLP-\ac{GNN}}~\cite{Parlier:2024}: the bipartite \ac{GNN} precoder ported to \ac{HBF}. The port keeps the six single-head attention layers of~\cite{Parlier:2024} with $64$ hidden units and trains a new model on each test realization for $300$ epochs with the negative sum rate as the loss. \ac{BS} $b$ takes for \ac{UE} $u$ the beam pair that best matches the dominant singular vectors of $\bH_{b,u}[q]$ over the band and serves the $\NtxRF$ \acp{UE} with the largest coefficients. For a stronger baseline, we keep the streams whose power is at least $0.1$ of the equal share and design their baseband \ac{BF} by \eqref{eq:slnr} and \eqref{eq:lmmse}, which raises its sum rate by $7\%$ to $28\%$ without extra signaling.

\item \textit{\ac{MAPPO}}~\cite{Yu:2022,Li:2024}: the multi-agent reinforcement learning method of~\cite{Li:2024}, in which each \ac{RF} chain of a \ac{BS} is an agent that observes a $K$-dimensional local state and selects a transmit beam, paired with the strongest receive beam toward it. We use the hyperparameters of~\cite{Li:2024} without tuning and report the better of the average over the last $50$ training episodes and the final policy without exploration.
\item \textit{Centralized \ac{GNN} with sparse upload + refinement}: the centralized \ac{GNN} with sparse upload followed by our refinement stage, for which the \ac{CPU} computes the needed interference from the sparse $\bG$, with $N_{\mathrm{rt}} = 3$.
\end{itemize}
We do not simulate three related designs: our earlier design~\cite{Lee:2025} trains its policy online for fixed \ac{UE} positions and has no counterpart under our per-block budget, the selection of~\cite{Yetis:2021} assumes that every access point serves every \ac{UE} coherently, and the association of~\cite{Liu:2022} follows the largest-gain rule of Local \ac{BSUA}.

\subsection{Effective sum rate versus number of UEs}\label{sec5B}

\begin{figure}[t!]
\centering
\includegraphics[width=\columnwidth]{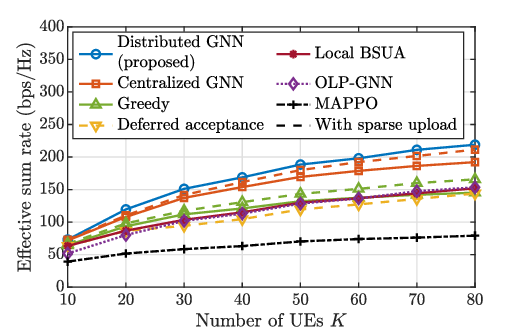}
\caption{Effective sum rate versus the number of \acp{UE} $K$ at $B = 10$ ($100$ network realizations per point, $50$ for OLP-\ac{GNN}, and $30$ for \ac{MAPPO}). Other parameters follow \tabref{tab:params}, with the shared $5$~Gbps backhaul and $t_{\mathrm{rt}} = 50~\mu$s. The proposed method attains the highest effective sum rate at every $K$ and $1.32\times$ the effective sum rate of Greedy with sparse upload at $K = 80$.}
\label{fig:eff_rate}
\end{figure}

The advantage of local inference grows with the number of \acp{UE}, as \figref{fig:eff_rate} shows for $B = 10$. The distributed \ac{GNN} attains the highest effective sum rate among the hybrid \ac{BF} methods at every $K$, although by less than $1\%$ at $K = 10$, reaching $219$ bps/Hz at $K = 80$ against $211$ ($95\%$ \ac{CI} of the per-realization ratio $[1.026, 1.051]$), $166$, and $152$ bps/Hz for the centralized \ac{GNN} with sparse upload, Greedy with sparse upload, and Local \ac{BSUA}. The gain over Greedy with sparse upload grows from $1.10\times$ at $K = 10$ to $1.32\times$.

The five round trips give the proposed method a lower multiplier than the sparse baselines in \tabref{tab:breakdown}, $0.630$ against $0.728$ for Greedy with sparse upload at $(35, 105)$, a loss that the $1.47\times$ higher raw sum rate outweighs. The dense upload of $\bG$ takes $47\%$ of the block at $(35, 105)$. The refinement stage gives our method a higher raw sum rate than the centralized \ac{GNN}.

The three baselines without an inter-\ac{BS} \ac{CSI} exchange attain lower effective sum rates than the proposed method at every $K$. Local \ac{BSUA}~\cite{Xin:2026} attains $152$ bps/Hz at $K = 80$, $31\%$ below the proposed method, since its \acp{BS} choose their \acp{UE} without any information about the other \acp{BS}. With \eqref{eq:slnr} and \eqref{eq:lmmse} in place of its local partial \ac{MMSE} precoding, its effective sum rate on the same pairs is up to $2\%$ lower, so the gap comes from the association and the beam selection. \kimname{} with sparse upload stays below Greedy with sparse upload at every point, since its max-min objective spreads the streams over the \acp{UE} without regard to the interference. OLP-\ac{GNN} represents each \ac{BS}--\ac{UE} pair by three scalar features of its channel, which discard the angular structure of the MIMO channel. With the borrowed hyperparameters and no tuning, \ac{MAPPO} attains $39$ to $79$ bps/Hz, and its rate changes by less than $0.5\%$ over $400$ episodes of $50$ steps, since each agent chooses among $64$ beams instead of $8$. The ratios of $1.86\times$ to $2.77\times$ compare the proposed method with that implementation.

\begin{table}[t!]

\centering
\caption{Round trips $N_{\mathrm{rt}}$, backhaul transfer time $t_{\mathrm{bh}}$ as a percentage of $T_{\mathrm{coh}}$, raw sum rate $R$, multiplier in \eqref{eq:reff}, and effective sum rate $R_{\mathrm{eff}}$ (bps/Hz) at $(B, K) = (35, 105)$ with the shared $5$ Gbps backhaul and $t_{\mathrm{rt}} = 50~\mu$s, with OLP-\ac{GNN} averaged over $50$ realizations. The per-realization ratio of $R_{\mathrm{eff}}$ of the proposed method to Greedy with sparse upload is $1.273$ ($95\%$ \ac{CI} $[1.260, 1.285]$).}
\label{tab:breakdown}
\footnotesize
\setlength{\tabcolsep}{3pt}
\begin{tabular}{@{} l c c c c c @{}}
\toprule
Method & $N_{\mathrm{rt}}$ & $t_{\mathrm{bh}}$ (\%) & $R$ & Multiplier & $R_{\mathrm{eff}}$ \\
\midrule
\makecell[l]{Distributed \ac{GNN}\\ (proposed)} & $5$ & $7.73$ & $605.5$ & $0.630$ & $\mathbf{381.6}$ \\
Centralized \ac{GNN} & $1$ & $46.8$ & $511.1$ & $0.301$ & $153.9$ \\
\makecell[l]{Centralized \ac{GNN}\\ with sparse upload} & $1$ & $15.6$ & $511.7$ & $0.613$ & $313.4$ \\
Greedy & $1$ & $46.8$ & $411.5$ & $0.301$ & $123.9$ \\
\makecell[l]{Greedy with\\ sparse upload} & $1$ & $4.06$ & $412.3$ & $0.728$ & $300.2$ \\
\makecell[l]{\kimname{} with\\ sparse upload} & $1$ & $4.06$ & $304.1$ & $0.728$ & $221.4$ \\
Local \ac{BSUA} & $1$ & $0.02$ & $327.6$ & $0.769$ & $251.8$ \\
OLP-\ac{GNN} & $1$ & $2.43$ & $348.7$ & $0.744$ & $259.6$ \\
\bottomrule
\end{tabular}
\end{table}

\subsection{Robustness across transmission power, system size, and BS hardware}\label{sec5C}

\begin{figure}[t!]
\centering
\includegraphics[width=\columnwidth]{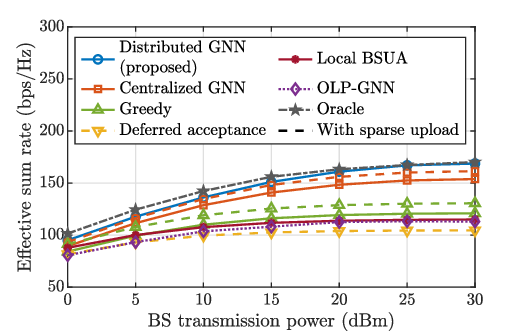}
\caption{
Effective sum rate versus the \ac{BS} transmission power at $(B, K) = (10, 40)$ ($100$ network realizations per point, $50$ for OLP-\ac{GNN}). Other parameters follow \tabref{tab:params}, with the shared $5$~Gbps backhaul and $t_{\mathrm{rt}} = 50~\mu$s. The points at $0$ and $5$ dBm lie outside the training range of $[10, 40]$ dBm. The gain of the proposed method over Greedy with sparse upload grows from $1.04\times$ at $0$ dBm to $1.29\times$ at $30$ dBm. The oracle is charged the dense upload of $\bG$, which understates its exchange.
}
\label{fig:snr_sweep}
\end{figure}

At $(10, 40)$, the proposed method attains the highest effective sum rate of the compared methods at every transmission power in \figref{fig:snr_sweep}, including the $0$ and $5$ dBm points below the training range of $[10, 40]$ dBm. The gain over Greedy with sparse upload grows from $1.04\times$ at $0$ dBm to $1.29\times$ at $30$ dBm. At $10$ dBm and below, the centralized \ac{GNN} with sparse upload comes within $2\%$, with the $95\%$ \ac{CI} of the per-realization ratio still above one. On the same realizations, the proposed method attains $96\%$ to $99\%$ of the raw sum rate of the oracle of \secref{sec3A} at $0$ to $15$ dBm and up to $2.6\%$ more at $20$ to $30$ dBm owing to the refinement.

\begin{figure}[t!]
\centering
\includegraphics[width=\columnwidth]{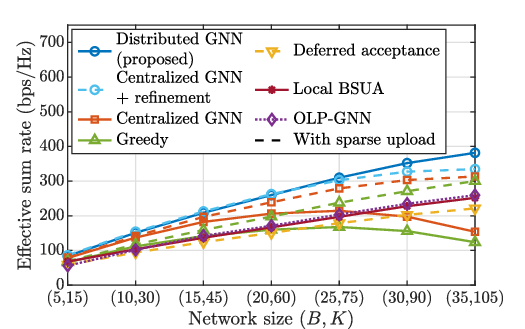}
\caption{
Effective sum rate versus the network size $(B, K)$ with $K = 3B$ in a fixed service area, using one model trained at $(10, 40)$ ($100$ network realizations per point, $50$ for OLP-\ac{GNN}). Other parameters follow \tabref{tab:params}, with the shared $5$~Gbps backhaul and $t_{\mathrm{rt}} = 50~\mu$s. The dashed light-blue curve is the centralized \ac{GNN} with sparse upload followed by our refinement stage, a variant of our method. At $(35, 105)$, the proposed method attains $1.27\times$ the effective sum rate of Greedy with sparse upload. The centralized \ac{GNN} and Greedy, which upload the dense $\bG$, peak at $(25, 75)$ since the dense upload grows with $B K$.
}
\label{fig:scaling}
\end{figure}

As the network densifies from $(B, K) = (5, 15)$ to $(35, 105)$ within the fixed $95$ m rhombus, a single \ac{GNN} trained at $(10, 40)$ attains $1.22\times$ to $1.31\times$ the effective sum rate of Greedy with sparse upload, as \figref{fig:scaling} shows. Since the mean \ac{BS} spacing at $B = 35$ is about $15$ m, the sweep raises the interference as well as the number of streams. The proposed method reaches $382$ bps/Hz at $(35, 105)$, which is $1.27\times$ Greedy with sparse upload and $1.52\times$ Local \ac{BSUA}. The dense centralized \ac{GNN} peaks at $(25, 75)$ because the dense upload grows with $B K$.
The variant with our refinement on the centralized \ac{GNN} exceeds the proposed method by up to $2.5\%$ for $B \leq 20$ because it uses two fewer round trips. It falls $7\%$ and $12\%$ below our method at $(30, 90)$ and $(35, 105)$ because it uploads the gains of all \acp{BS}.

Although it is trained with identical \acp{BS}, the model also runs on networks whose \acp{BS} differ in hardware, a setting that limits beam selection models trained for one antenna configuration~\cite{Kilinc:2026}. Since the nodes of the graph are beams and the beam index feature of \eqref{eq:node_feat} is normalized by the array size of each \ac{BS}, \acp{BS} with different hardware enter the same model without retraining. \tabref{tab:hetero} compares three such networks at $(10, 40)$ with the network of identical \acp{BS} on the same realizations. The proposed method keeps its gain in all three, and its ratio to Greedy with sparse upload grows from $1.30$ to $1.34$ with mixed \ac{RF} chain budgets and to $1.37$ with mixed array sizes. With arrays larger than in training, the ratio stays at $1.29$. The hardware changes the effective sum rate of every method by a similar amount, for example by about $-22\%$ when half of the \acp{BS} have $4 \times 4$ arrays with two \ac{RF} chains.

\begin{table}[t!]
\centering
\caption{Effective sum rate (bps/Hz) of the proposed method, Greedy, and the centralized \ac{GNN}, the latter two with sparse upload, at $(10, 40)$ for different \ac{BS} hardware. One model trained with identical \acp{BS} serves every case.}
\label{tab:hetero}
\footnotesize
\setlength{\tabcolsep}{3pt}
\begin{tabular}{@{} l c c c @{}}
\toprule
\ac{BS} hardware & Proposed & \makecell{Greedy,\\ sparse} & \makecell{Cen.\ \ac{GNN},\\ sparse} \\
\midrule
All $8 \times 8$, $4$ \ac{RF} & $169.7$ & $130.6$ & $161.4$ \\
$8 \times 8$, $2$/$4$/$6$ \ac{RF} & $166.5$ & $123.8$ & $157.3$ \\
Half $4 \times 4$, $2$ \ac{RF} & $132.5$ & $96.7$ & $125.6$ \\
One third $16 \times 8$, $4$ \ac{RF} & $179.3$ & $139.5$ & $169.0$ \\
\bottomrule
\end{tabular}
\end{table}

\subsection{Sensitivity to coherence time, backhaul, and CSI error}\label{sec5D}

\begin{figure}[t!]

\centering
\includegraphics[width=\columnwidth]{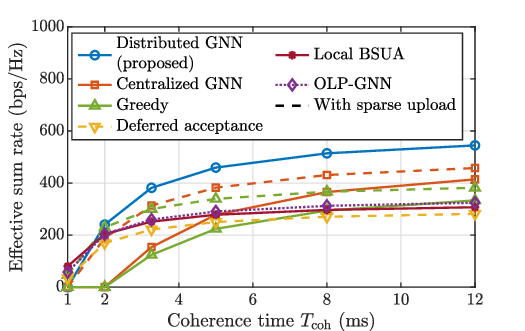}
\caption{Effective sum rate versus the coherence time $T_{\mathrm{coh}}$ at $({B}, K) = (35, 105)$. Other parameters follow \tabref{tab:params}, with the shared $5$~Gbps backhaul and $t_{\mathrm{rt}} = 50~\mu$s. The proposed method attains the highest effective sum rate for $T_{\mathrm{coh}} \geq 2$ ms. At $T_{\mathrm{coh}} = 1$ ms, a \ac{UE} speed of $16$ km/h, the effective sum rate of the proposed method is zero, since its pilots and five round trips take the whole coherence block.}
\label{fig:tcoh}
\end{figure}

The proposed method attains the highest effective sum rate at $(35, 105)$ for coherence times of at least $2$ ms, as \figref{fig:tcoh} shows for $1$, $2$, and $3.26$ ms, which correspond to $16$, $8$, and $5$ km/h. At $1$ ms, the pilots and the five round trips leave no time for the data, whereas Local \ac{BSUA}, Greedy with sparse upload, and OLP-\ac{GNN} keep $80$, $47$, and $58$ bps/Hz. At $(10, 40)$ and $2$ ms, the centralized \ac{GNN} with sparse upload exceeds it by $4\%$.

\begin{figure}[t!]
\centering
\includegraphics[width=\columnwidth]{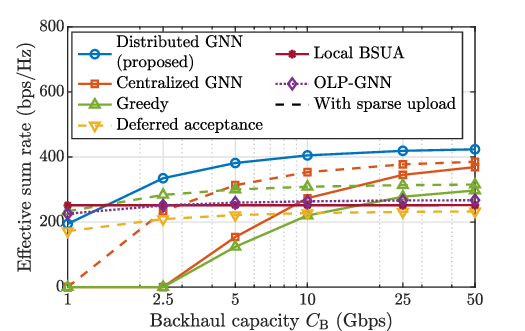}
\caption{
Effective sum rate versus the capacity $C_{\mathrm{B}}$ of one backhaul link shared by all \acp{BS} at $(B, K) = (35, 105)$. Other parameters follow \tabref{tab:params}, with $t_{\mathrm{rt}} = 50~\mu$s. The sparse uploads use the settings of \tabref{tab:params} at every $C_{\mathrm{B}}$. The centralized \ac{GNN} has zero effective sum rate with the dense upload below $5$ Gbps and with the sparse upload at $1$ Gbps.
}
\label{fig:cf_sensitivity}
\end{figure}

At $(35, 105)$, the proposed method exceeds Greedy with sparse upload above $1.35$ Gbps and Local \ac{BSUA} above $1.32$ Gbps in \figref{fig:cf_sensitivity}. The ratio of the effective sum rate to that of Greedy with sparse upload grows from $0.83$ at $1$ Gbps to $1.34$ at $50$ Gbps. At $50$ Gbps, the gains over the centralized \ac{GNN} with sparse and dense upload are $1.10\times$ and $1.15\times$.

\begin{figure}[t!]

\centering
\includegraphics[width=\columnwidth]{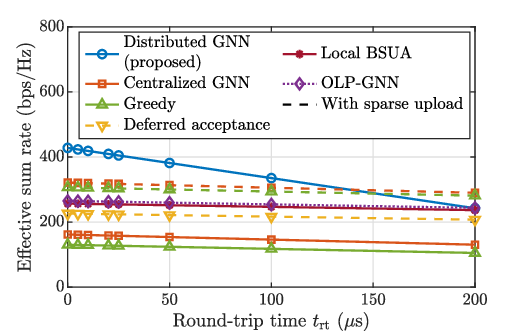}
\caption{Effective sum rate versus the round-trip time $t_{\mathrm{rt}}$ of one exchange at $({B}, K) = (35, 105)$. Other parameters follow \tabref{tab:params}, with the shared $5$~Gbps backhaul. The proposed method attains the highest effective sum rate for $t_{\mathrm{rt}} \leq 138~\mu$s. The High25 and High100 classes of the eCPRI requirements~\cite{eCPRI:2018} correspond to $t_{\mathrm{rt}} = 50$ and $200~\mu$s.}
\label{fig:rtt}
\end{figure}

\figref{fig:rtt} shows that the proposed method attains the highest effective sum rate at $(35, 105)$ for round-trip times $t_{\mathrm{rt}}$ up to $138~\mu$s. The centralized \ac{GNN} with sparse upload, Greedy with sparse upload, and Local \ac{BSUA} overtake the proposed method at $138$, $152$, and $207~\mu$s. At $(10, 40)$, these values are $74$, $171$, and $217~\mu$s. The High25 and High100 classes of~\cite{eCPRI:2018} correspond to round trips of $50$ and $200~\mu$s. The proposed method thus needs a latency close to the High25 class.

Among the variants in \tabref{tab:ablation}, removing the information of the accepted rows lowers the effective sum rate of the proposed method the most, by $18\%$ at $(10, 40)$ and $31\%$ at $(35, 105)$, since the refinement then cannot evaluate the rates of the streams of other \acp{BS}. Removing it only from the selection rounds changes the effective sum rate by less than $1\%$ because the refinement receives the same values. Without the column statistics, it drops by $6\%$ at $(35, 105)$. Conflict resolution alone and the shared embeddings each lose $3\%$ there.
\begin{table}[t!]

\centering
\caption{Ratio of the average effective sum rate of each variant to that of the proposed method at $(B,K)=(10,40)$ and $(35,105)$ with $t_{\mathrm{rt}}=50~\mu$s. Removing the information of the accepted rows costs the most.}
\label{tab:ablation}
\footnotesize
\setlength{\tabcolsep}{4pt}
\begin{tabular}{@{} l c c c @{}}
\toprule
Variant & $N_{\mathrm{rt}}$ & $(10, 40)$ & $(35, 105)$ \\
\midrule
Without the refinement stage & $3$ & $0.884$ & $0.878$ \\
Without the round-wise objective & $5$ & $0.979$ & $0.979$ \\
With shared receive-side embeddings & $5$ & $0.997$ & $0.967$ \\
Without the column statistics & $4$ & $0.997$ & $0.944$ \\
Without the information of the accepted rows & $5$ & $0.817$ & $0.689$ \\
Conflict resolution only & $3$ & $0.991$ & $0.973$ \\

\bottomrule
\end{tabular}
\end{table}

The raw sum rate of the proposed method changes by less than $3\%$ for uplink pilot powers down to $10$ dB below the default $23$ dBm, as \tabref{tab:csi} shows at $(10, 40)$. The beams, the column statistics, and the swaps all use the estimated channels. At $-30$ dB, with a serving-link \ac{NMSE} of $-0.3$ dB, it drops by $35\%$, and its gain over Greedy with sparse upload is $1.12\times$.

\begin{table}[t!]

\centering
\caption{Raw sum rates (bps/Hz) and effective sum rate ratio of the proposed method and Greedy with sparse upload at $(10, 40)$ versus the uplink pilot power offset from $23$ dBm ($30$ network realizations), with the median over the realizations of the per-realization median serving-link \ac{NMSE}.}
\label{tab:csi}
\footnotesize
\setlength{\tabcolsep}{4pt}
\begin{tabular}{@{} l c c c c c c @{}}
\toprule
Offset (dB) & Perfect \ac{CSI} & $+10$ & $0$ & $-10$ & $-20$ & $-30$ \\
\midrule
\ac{NMSE} (dB) & -- & $-53.6$ & $-48.8$ & $-36.1$ & $-8.5$ & $-0.3$ \\
Proposed & $243.4$ & $238.3$ & $240.2$ & $238.4$ & $226.0$ & $159.0$ \\
Greedy, sparse & $166.4$ & $164.4$ & $165.2$ & $166.5$ & $157.5$ & $133.9$ \\
$R_{\mathrm{eff}}$ ratio & $1.34$ & $1.33$ & $1.33$ & $1.32$ & $1.33$ & $1.12$ \\
\bottomrule
\end{tabular}
\end{table}

\textit{Limitations:} The five round trips require a low-latency backhaul, and at $(35, 105)$ the proposed method attains the highest effective sum rate only for $t_{\mathrm{rt}} \leq 138~\mu$s. The simulations assume ideal \ac{RF} hardware, perfect synchronization among the \acp{BS}, and no processing time at the \acp{BS} or the \ac{CPU}. Hardware impairments are left for future work.

\section{Conclusion and future work}\label{sec:conclusion}

This paper proposed a distributed \ac{GNN} for the joint \ac{BS}--\ac{UE} association and hybrid beam configuration of \ac{mmWave} cell-free MIMO networks.
With $35$ \acp{BS} and $105$ \acp{UE}, the proposed method attains $1.27\times$ and $1.52\times$ the effective sum rates of Greedy with sparse upload and Local \ac{BSUA}. A single model trained at $(B, K) = (10, 40)$ applies without retraining up to $(35, 105)$ and to \acp{BS} with different array sizes and \ac{RF} chain budgets. At $(35, 105)$, the proposed method attains the highest effective sum rate of all methods for round-trip times up to $138~\mu$s and coherence times of at least $2$ ms. Future work includes adapting the number of round trips to the latency and the coherence time.

\bibliographystyle{IEEEtran}
\bibliography{ref_rev}

\end{document}